\documentclass[numbers,final]{assets/preprint}
\usepackage{amsmath,amssymb,mathtools,array,adjustbox,xurl,needspace,enumitem,flafter,fix-cm}
\usepackage{lmodern}

\usepackage{bookmark}
\newcommand{\ppheading}[1]{\Needspace{5\baselineskip}\phantomsection\subsection*{#1}\addcontentsline{toc}{subsection}{#1}}

\newcommand{\ppcaption}[1]{\par\vspace{4pt}{\small\raggedright #1\par}}
\newcommand{\tcaption}[1]{{\small\raggedright #1\par}\vspace{5pt}}
\newcommand{\tlegend}[1]{\par\vspace{3pt}{\footnotesize\raggedright #1\par}}

\newcommand{\dest}[1]{\phantomsection\hypertarget{#1}{}\label{pg:#1}}
\newcommand{\refentry}[2]{\par\noindent\hangindent=2.3em\hangafter=1\makebox[2.3em][l]{\hypertarget{#1}{[#2]}}}
\newcommand{\cnum}[2]{\hyperlink{#1}{#2}}
\newcommand{\citegroup}[1]{\nobreak\hspace{.16em}{\color{preprintaccent}[#1]}}

\hypersetup{pdftitle={EMBRACE: Reformulating tensor coupling in equivariant interatomic potentials for efficient atomistic simulations},pdfauthor={Minwoo Kim and Yousung Jung},pdfsubject={Computational physics}}
\title{EMBRACE: Reformulating tensor coupling in equivariant interatomic potentials for efficient atomistic simulations}
\author[1]{Minwoo Kim}
\author[1,2,*]{Yousung Jung}
\affiliation[1]{\small Department of Chemical and Biological Engineering (BK21 four), and Institute of Chemical Processes, Seoul National University, 1 Gwanak-ro, Gwanak-gu, Seoul 08826, Korea}
\affiliation[2]{\small Institute of Engineering Research, Seoul National University, 1 Gwanak-ro, Gwanak-gu, Seoul 08826, Korea}
\contribution[*]{Corresponding author}
\abstract{Machine learning interatomic potentials (MLIPs) have expanded system sizes and timescales accessible to accurate atomistic simulations, enabling microscopic descriptions of macroscopic molecular and material properties. Although equivariant representations systematically describe atomic geometry, spherical tensor product costs hinder accurate, fast and stable simulations of large, complex systems. We introduce EMBRACE, which separates angular resolution from the degree of directional tensor coupling. An exact factorization of irreducible Cartesian tensor products reuses shared contractions without changing the retained equivariant maps, while higher degree invariant projections encode finer angular correlations in scalar messages. On 3BPA, hybrid coupling approaches full tensor product force accuracy at substantially lower evaluation cost. Hybrid coupling also achieves high accuracy for both forces and liquid water polarizability in NequIP, demonstrating its transferability beyond EMBRACE. Across molecular and material benchmarks, EMBRACE supports accurate, fast and stable dynamics beyond training conditions and extends to a universal potential for demanding materials simulations.
}
\date{\today}
\correspondence{Yousung Jung (\email{yousung.jung@snu.ac.kr})}
\begin{document}
\maketitle
\vspace{5pt}
\section{Introduction}

Atomistic simulations have provided microscopic insight into biomolecules, lithium-ion battery electrolytes and catalysts\citegroup{\cnum{d0p156}{1},\cnum{d0p157}{2},\cnum{d0p158}{3}}, with their predictive accuracy and accessible scales determined by how interatomic interactions are described. Classical force fields enable molecular dynamics (MD) over extended spatial and temporal scales, but their functional forms and parameterizations can limit transferability\citegroup{\cnum{d0p159}{4},\cnum{d0p160}{5}}. Quantum-mechanical methods such as density functional theory describe these interactions through electronic structure, at a computational cost that restricts system sizes and timescales\citegroup{\cnum{d0p161}{6}}. Building on the work of Behler and Parrinello\citegroup{\cnum{d0p162}{7}} and subsequent advances in deep learning\citegroup{\cnum{d0p163}{8}}, machine learning interatomic potentials (MLIPs) bridge this gap by learning from quantum-mechanical reference data\citegroup{\cnum{d0p164}{9},\cnum{d0p165}{10}}, enabling larger, longer simulations at near-reference accuracy\citegroup{\cnum{d0p166}{11},\cnum{d0p167}{12}}.

Progress in MLIPs reflects how models represent local environments and exchange geometric information between atoms\citegroup{\cnum{d0p168}{13}}. Local descriptors encode chemical identities and spatial arrangements while respecting physical symmetries, as in Gaussian approximation potentials (GAP) and DeePMD\citegroup{\cnum{d0p160}{5},\cnum{d0p169}{14}}. Smooth overlap of atomic positions (SOAP) describes local environments through rotationally invariant correlations of neighbor densities\citegroup{\cnum{d0p170}{15}}. The atomic cluster expansion (ACE) provides a systematic many-body basis refined by increasing body order and basis size\citegroup{\cnum{d0p171}{16}}. Graph atomic cluster expansion (GRACE) extends this framework to graph basis functions describing semilocal interactions\citegroup{\cnum{d0p172}{17}}.

Message passing neural networks (MPNNs) iteratively exchange geometric information between neighboring atoms\citegroup{\cnum{d0p173}{18}}. SchNet updates scalar features using distance-dependent continuous-filter convolutions, while PaiNN propagates directional information through equivariant vectors\citegroup{\cnum{d0p174}{19},\cnum{d0p175}{20}}. NequIP couples irreducible tensor features with different $l$ through equivariant tensor products, achieving high data efficiency\citegroup{\cnum{d0p176}{21}}. MACE uses ACE expansions to construct higher-body-order messages\citegroup{\cnum{d0p177}{22}}.

In many equivariant MLIPs, these interactions involve spherical harmonics and tensor products computed with Clebsch-Gordan coefficients\citegroup{\cnum{d0p176}{21},\cnum{d0p177}{22}}. The high computational cost of these operations motivates two complementary approaches: reformulating tensor products and changing the coupling operations in message passing. In the spherical basis, tensor products can be rewired and accelerated using edge-aligned SO(2) convolutions and Fourier-based Gaunt tensor products\citegroup{\cnum{d0p178}{23},\cnum{d0p179}{24}}. An alternative reformulation expresses the same irreducible representations and their tensor products in a Cartesian basis, which uses interatomic vector components without explicit Clebsch-Gordan coefficients and directly represents tensorial properties\citegroup{\cnum{d0p180}{25},\cnum{d0p181}{26}}. CACE combines Cartesian ACE descriptors with message passing\citegroup{\cnum{d0p168}{13}}. CAMP builds on moment tensor potentials (MTP)\citegroup{\cnum{d0p182}{27}}, extending Cartesian moment contractions to iterative equivariant feature updates\citegroup{\cnum{d0p183}{28}}. TensorNet combines equivariant features through matrix operations\citegroup{\cnum{d0p184}{29}}. ICTP explicitly defines products of irreducible Cartesian tensors, while TACE constructs equivariant many-body features through tensor contractions and irreducible decomposition\citegroup{\cnum{d0p180}{25},\cnum{d0p185}{30}}. CarNet provides a framework for irreducible Cartesian natural tensors\citegroup{\cnum{d0p181}{26}}.

However, Cartesian representations alone do not guarantee faster equivariant message passing, and strategies for accelerating spherical tensor products may not carry over to Cartesian space\citegroup{\cnum{d0p185}{30}}. Evaluating Cartesian coupling paths independently incurs redundant contractions and costly symmetric trace-free projections, motivating an algebraic reformulation that exploits the structure of Cartesian edge tensors.

The second approach concerns how angular information at higher $l$ enters a message. Extending the spherical harmonic expansion resolves finer angular structure in local environments, but the cost of using this information depends on the coupling paths retained. Conventional tensor products couple these harmonics with atomic features to transmit directional information\citegroup{\cnum{d0p177}{22},\cnum{d0p181}{26}}, whereas recent models restrict message passing to invariant projections encoding same-$l$ alignment in scalar messages\citegroup{\cnum{d0p186}{31},\cnum{d0p187}{32},\cnum{d0p188}{33}}. Rather than competing alternatives, these strategies can naturally partition across angular degrees within the interaction layer (\hyperlink{d0p14}{\textbf{Table 1}}): tensor products preserve low-$l$ directional coupling at modest cost, while invariant projections supply high-$l$ angular resolution through lightweight scalar messages.

\begin{table}[htbp]
\dest{d0p14}\pdfbookmark[3]{Table 1}{Table1}\tcaption{\textbf{Table 1. Angular degrees of atomic features, edge angular bases and outputs in equivariant message construction.}}
\begingroup\renewcommand{\small}{\fontsize{8.2}{10.1}\selectfont}\small \setlength{\tabcolsep}{2.6pt}\renewcommand{\arraystretch}{1.38}
\begin{adjustbox}{max width=\linewidth,center}
\begin{tabular}{>{\centering\arraybackslash}m{69pt}>{\centering\arraybackslash}m{18pt}>{\centering\arraybackslash}m{73pt}>{\centering\arraybackslash}m{77pt}>{\centering\arraybackslash}m{74pt}>{\centering\arraybackslash}m{111pt}}
\toprule
\textbf{Coupling strategy} & \multicolumn{2}{>{\centering\arraybackslash}m{96.2pt}}{\textbf{Atomic feature}\newline $l_{1}$} & \textbf{Edge angular basis}\newline $l_{2}$ & \textbf{Edge-coupling output}\newline $l$ & \textbf{Representative models} \\
\midrule
\textbf{Tensor products} & \multicolumn{2}{>{\centering\arraybackslash}m{96.2pt}}{$l_{1} \leq L_{\mathrm{in}}$} & $l_{2} \leq l_{\max}$ & Allowed\par $l \leq L_{\mathrm{out}}$ & NequIP\citegroup{\cnum{d0p176}{21}},\allowbreak MACE\citegroup{\cnum{d0p177}{22}},\allowbreak CarNet\citegroup{\cnum{d0p181}{26}},\allowbreak SevenNet\citegroup{\cnum{d0p204}{49}} \\
\midrule
\textbf{Invariant projection} & \multicolumn{2}{>{\centering\arraybackslash}m{96.2pt}}{$l_{1} \leq l_{\max}$} & $l_{2} = l_{1}$ & $l = 0$ & SO3KRATES\citegroup{\cnum{d0p186}{31}},\allowbreak GotenNet\citegroup{\cnum{d0p187}{32}},\allowbreak HEGNN\citegroup{\cnum{d0p188}{33}} \\
\midrule
\multirow{2}{=}{\centering \textbf{Hybrid coupling}} & TP & $l_{1} \leq l_{\mathrm{cut}}$ & $l_{2} \leq l_{\mathrm{cut}}$ & Allowed\par $l \leq l_{\mathrm{cut}}$ & \multirow{2}{=}{\centering EMBRACE\par (this work)} \\
 & IP & $l_{\mathrm{cut}} < l_{1} \leq l_{\max}$ & $l_{2} = l_{1}$ & $l = 0$ &  \\
\bottomrule
\end{tabular}
\end{adjustbox}
\endgroup
\tlegend{$L_{\mathrm{in}}$ and $L_{\mathrm{out}}$ denote the maximum angular degrees of the atomic input features and edge-coupling outputs, respectively. Allowed tensor-product paths satisfy the triangle and parity rules within the representations retained by each model. For invariant projection, the second input may be a neighboring atom's feature, depending on the model.}
\end{table}

We introduce EMBRACE (Equivariant Mixed Basis Represented Atomic Cluster Expansion), an interatomic potential that couples atomic features through Cartesian tensor products up to $l_{\mathrm{cut}}$ and uses spherical invariant projections to encode local angular correlations up to $l_{\max}$ in scalar messages without basis conversion. Exploiting the fact that a single edge direction determines every edge angular tensor, we reformulate the retained Cartesian products into operations that eliminate redundancy while preserving the exact equivariant map. On 3BPA, this hybrid coupling approaches full tensor product accuracy at a fraction of the inference cost. Extending hybrid coupling to NequIP demonstrates its applicability to both force prediction and anisotropic tensorial properties, pointing to its potential as a model-agnostic coupling strategy. EMBRACE generalizes across compositions and densities in lithium phosphorus sulfide and across conformations of Ac-Ala\textsubscript{3}-NHMe, with stable MD in both systems. We further extend EMBRACE to a universal model that achieves several-fold speedups over other potentials trained on the same data, handles the largest systems in the single-GPU silicon MD benchmark and captures phenomena ranging from solid-state phase transitions to sputtering under energetic impact.

\Needspace{8\baselineskip}\section{Results}

\Needspace{6\baselineskip}\subsection{Formulation of Equivariant Tensor Coupling}

\begin{figure}[htbp]
\dest{d0p20}\pdfbookmark[3]{Figure 1}{Figure1}\centering
\includegraphics[width=0.945\linewidth,height=0.72\textheight,keepaspectratio]{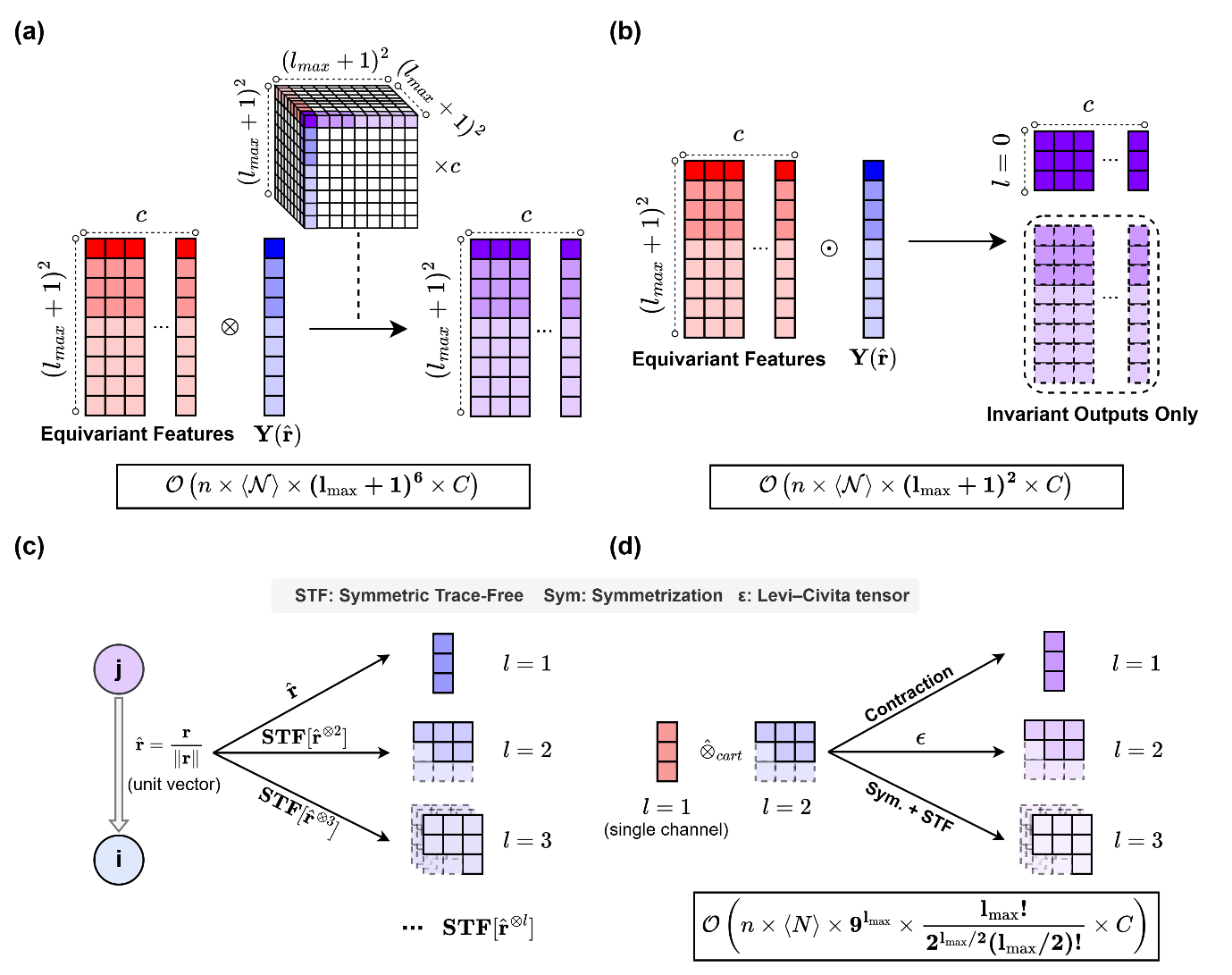}
\ppcaption{\textbf{Figure 1. Comparison of tensor coupling operations and their computational scaling.} \textbf{a} Conventional SO(3) tensor product between equivariant features and spherical harmonics. \textbf{b} Invariant projection which reduces computational cost but retains only invariant tensor product components. \textbf{c} Construction of irreducible Cartesian edge tensors as symmetric trace-free tensor powers of the unit direction vector. \textbf{d} Tensor products of irreducible Cartesian tensors with $l$ = 1 and 2 yield outputs with $l$ = 1, 2, and 3 through index contractions and Levi-Civita tensor, followed by symmetrization and trace removal.}
\end{figure}

We first examine how tensor products and invariant projections combine atomic features and local geometry into interatomic messages. In the spherical formulation, atomic features $h_{i,c}^{lm}$ are indexed by $l$, component $m = - l,\ldots,l$ and channel $c$. Spherical harmonics of the unit direction vector ${\widehat{\mathbf{r}}}_{ij}\ $provide the angular basis. The tensor product combines the neighboring atomic feature with this basis to produce an equivariant output (\hyperlink{d0p20}{\textbf{Fig. 1a}}),

\begin{equation*}
\hypertarget{d0p23}{}\left\lbrack h_{j,c}^{\left( l_{1} \right)} \otimes Y^{\left( l_{2} \right)}\left( {\widehat{r}}_{ij} \right) \right\rbrack_{m}^{(l)} = \sum_{m_{1},m_{2}}\mathcal{C}_{l_{1}m_{1},l_{2}m_{2}}^{lm}\, h_{j,c}^{l_{1}m_{1}}\, Y_{l_{2}m_{2}}\left( {\widehat{r}}_{ij} \right),\tag{1}
\end{equation*}

where $\mathcal{C}$ denotes Clebsch-Gordan coefficients and the allowed values of $l$ satisfy $\left| l_{1} - l_{2} \right| \leq l \leq l_{1} + l_{2}$. The product combines information across $l$ to produce scalar and non-scalar outputs. For $n$ atoms, an average of $\left\langle N \right\rangle$ neighbors and $C$ channels, direct dense, channelwise message construction over all allowed paths through $l_{\max}$ costs $\mathcal{O}\left( n \times \left\langle N \right\rangle \times C \times \left( l_{\max} + 1 \right)^{6} \right)$\,\citegroup{\cnum{d0p186}{31}}.

Because energy is scalar, invariant projections incorporate angular information by combining features with the same $l$ into scalar quantities (\hyperlink{d0p20}{\textbf{Fig. 1b}}). In a real spherical harmonic basis, this gives, up to normalization,

\begin{equation*}
\hypertarget{d0p26}{}p_{ij,c}^{(l)} = \sum_{m = - l}^{l}h_{j,c}^{lm}\, Y_{lm}\left( {\widehat{r}}_{ij} \right).\tag{2}
\end{equation*}

The projection sums $2l + 1$ components for each $l$, at a cost of $\mathcal{O}\left( n \times \left\langle N \right\rangle \times C \times \left( l_{\max} + 1 \right)^{2} \right)$. It retains scalar correlations but omits non-scalar outputs, including couplings between different $l$. Contracting features with the same $l$ on neighboring atoms gives an invariant correlation between their representations\citegroup{\cnum{d0p188}{33}}.

The same irreducible representations can be expressed using symmetric trace-free Cartesian tensors. Here, angular tensors are constructed from repeated outer products of the unit direction vector ${\widehat{\mathbf{r}}}_{ij}$, followed by symmetric trace-free projection (\hyperlink{d0p20}{\textbf{Fig. 1c}})\citegroup{\cnum{d0p180}{25}},

\begin{equation*}
\hypertarget{d0p29}{}T^{(l)}\left( {\widehat{r}}_{ij} \right) = \mathcal{N}_{l}\,{\mathrm{STF}}\left\lbrack {\widehat{r}}_{ij}^{\otimes l} \right\rbrack,\tag{3}
\end{equation*}

where STF denotes the symmetric trace-free projection and $\mathcal{N}_{l}$ is a normalization factor. Symmetry and tracelessness leave $2l + 1$ independent components for each $l$, matching the spherical representation. The Cartesian counterpart of \hyperlink{d0p23}{Eq. (1)} couples the symmetric trace-free atomic feature $H_{j,c}^{\left( l_{1} \right)}$ with the edge tensor $T_{ij}^{\left( l_{2} \right)} \equiv T^{\left( l_{2} \right)}\left( {\widehat{r}}_{ij} \right)$ through contractions followed by STF projection (\hyperlink{d0p20}{\textbf{Fig. 1d}})\citegroup{\cnum{d0p180}{25},\cnum{d0p181}{26}},

\begin{equation*}
\hypertarget{d0p32}{}\left\lbrack H_{j,c}^{\left( l_{1} \right)} \otimes_{\mathrm{Cart}}T_{ij}^{\left( l_{2} \right)} \right\rbrack^{(l)} = \mathcal{N}_{l_{1}l_{2}}^{(l)}\,\begin{cases}
{\mathrm{STF}}\left\lbrack H_{j,c}^{\left( l_{1} \right)} \cdot_{k}T_{ij}^{\left( l_{2} \right)} \right\rbrack, & l_{1} + l_{2} - l = 2k \\
{\mathrm{STF}}\left\lbrack \epsilon:\left( H_{j,c}^{\left( l_{1} \right)} \cdot_{k}T_{ij}^{\left( l_{2} \right)} \right) \right\rbrack, & l_{1} + l_{2} - l = 2k + 1
\end{cases}\tag{4}
\end{equation*}

where $\cdot_{k}$ contracts $k$ index pairs and $\mathcal{N}_{l_{1}l_{2}}^{(l)}$ normalizes each coupling path. For $k = 0$, this gives an outer product. When $l_{1} + l_{2} - l = 2k + 1$, the Levi-Civita tensor $\boldsymbol{\epsilon}$ contracts one further index per input and contributes one output index. For inputs with $l = 1,\ 2$, these operations yield outputs with $l = 1,\ 2,\ 3$ (\hyperlink{d0p20}{\textbf{Fig. 1d}}). In direct implementations with explicit symmetrization, Cartesian message construction scales as $\mathcal{O}\left( n \times \left\langle N \right\rangle \times C \times 9^{l_{\max}} \times \frac{l_{\max}!}{2^{l_{\max}/2} \times \left( l_{\max}/2 \right)!} \right)$\citegroup{\cnum{d0p180}{25}}.

To reduce this cost, we build our factorized formulation on a central observation: Cartesian tensor products along different coupling paths contain common contractions with the unit direction vector. We rewrite the products in \hyperlink{d0p32}{Eq. (4)} in terms of these contractions, computing each once and reusing it to construct multiple outputs. \hyperlink{d0p34}{\textbf{Figure 2c}} illustrates this for a vector $\mathbf{v}_{j}$ and a symmetric trace-free tensor $\mathbf{q}_{j}$ with $l = 2$. Writing $\widehat{\mathbf{r}}$ for the unit direction vector and $\mathbf{T}^{(2)} = \frac{3}{2}\widehat{\mathbf{r}} \otimes \widehat{\mathbf{r}} - \frac{1}{2}\mathbf{I}$ for its $l = 2$ tensor, products involving $\mathbf{q}_{j}$ become

\begin{equation*}
\hypertarget{d0p37}{}\mathbf{b}_{ij} = \mathbf{q}_{j}\widehat{\mathbf{r}}.\tag{5}
\end{equation*}

\begin{equation*}
\hypertarget{d0p38}{}\mathbf{q}_{j}:\mathbf{T}^{(2)} = \frac{3}{2}\widehat{\mathbf{r}} \cdot \mathbf{b}_{ij}.\tag{6}
\end{equation*}

\begin{equation*}
\hypertarget{d0p39}{}\mathrm{STF}\left\lbrack \mathbf{q}_{j}\mathbf{T}^{(2)} \right\rbrack = \mathrm{STF}\left\lbrack \frac{3}{2}\mathbf{b}_{ij} \otimes \widehat{\mathbf{r}} - \frac{1}{2}\mathbf{q}_{j} \right\rbrack.\tag{7}
\end{equation*}

\clearpage
\noindent\begin{minipage}[c][\textheight][c]{\linewidth}
\dest{d0p34}\pdfbookmark[3]{Figure 2}{Figure2}\centering
\vspace*{-29pt}%
\includegraphics[width=\linewidth,height=1.067\textheight,keepaspectratio]{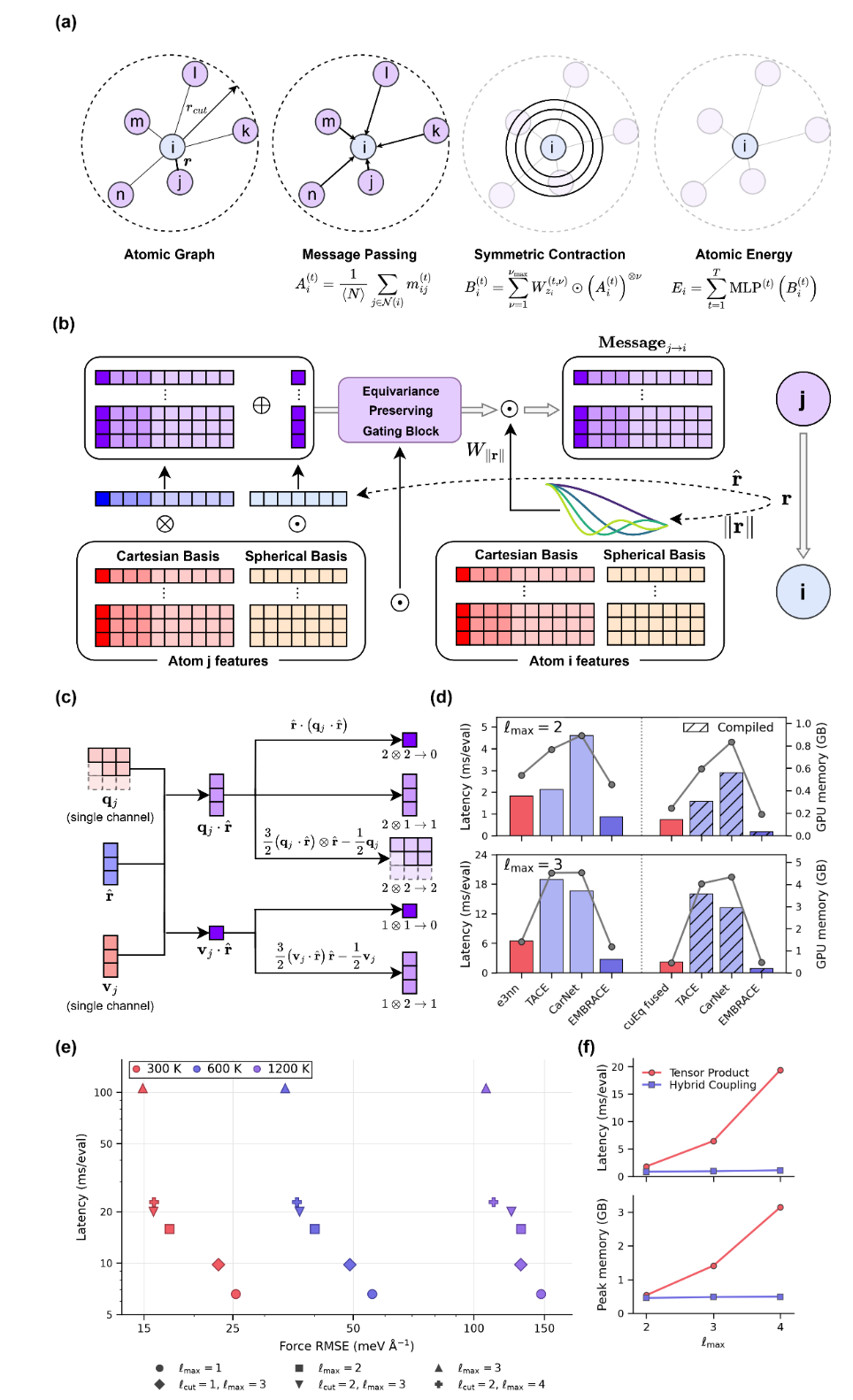}\par
\vspace*{-17pt}%
\end{minipage}\par
\newpage
\ppcaption{\textbf{Figure 2. EMBRACE architecture and evaluation of its coupling operations.} \textbf{a} Model architecture, including atomic graph construction, message passing, symmetric contraction and atomic energy prediction. \textbf{b} Equivariant message construction using Cartesian and spherical features, radial filters, and an invariant gating block. \textbf{c} Representative example of a factorized Cartesian tensor product, in which input tensors with $l$ = 1 and 2 are combined with the unit direction vector to produce the allowed output values of $l$. \textbf{d} Forward kernel microbenchmark of tensor products and scatter aggregation at $l_{\max}\ $= 2 and 3. Hatched bars indicate compiled execution. \textbf{e} EMBRACE inference latency of a single structure versus force RMSE for different $l_{\max}$ and $l_{\mathrm{cut}}$ settings on 3BPA. \textbf{f} Forward kernel microbenchmark comparing full spherical tensor products in e3nn and $l$-dependent hybrid coupling in EMBRACE with increasing $l_{\max}$.}
\medskip

Computing $\mathbf{b}_{ij}$ once supplies the $2 \otimes 1 \rightarrow 1$, $2 \otimes 2 \rightarrow 0$ and $2 \otimes 2 \rightarrow 2$ paths. Likewise, $\mathbf{v}_{j} \cdot \widehat{\mathbf{r}}$ is shared by $1 \otimes 1 \rightarrow 0$ and $1 \otimes 2 \rightarrow 1$. Each path retains its normalization and reproduces the corresponding unfactorized Cartesian output. Factorization thus removes repeated contractions without changing the selected tensor product interactions. We apply this factorization to retained paths through $l = 3$.

We combine these factorized products with invariant projections to construct hybrid messages (\hyperlink{d0p34}{\textbf{Fig. 2b}}). Tensor products retain equivariant interactions up to $l_{\mathrm{cut}},$ while invariant projections, computed directly from spherical harmonics to avoid the growing cost of explicitly constructing Cartesian tensors and applying STF projections, incorporate angular information for $l_{\mathrm{cut}} < l \leq l_{\max}$ into scalar messages. Because high-$l$ spherical projections enter purely as invariant scalars, both bases combine within one layer without basis conversion overhead; hybrid coupling thus partitions angular degrees by scaling while exact factorization minimizes the cost of retained directional paths.

Symmetric contractions of aggregated messages construct many-body features (\hyperlink{d0p34}{\textbf{Fig. 2a}}). Layerwise readouts predict atomic contributions that sum to potential energy. Message construction, feature updates and readout are detailed in \hyperlink{d0p85}{\textbf{Methods}}, with full Cartesian tensor product expressions in \textcolor{preprintaccent}{\textbf{Supplementary Note 1}}.

\Needspace{6\baselineskip}\subsection{Computational Efficiency and Predictive Accuracy}

We benchmark factorized Cartesian tensor products on an NVIDIA RTX PRO 6000 Blackwell GPU, comparing latency and peak GPU memory with spherical and Cartesian implementations (\hyperlink{d0p34}{\textbf{Fig. 2d}} and \textcolor{preprintaccent}{\textbf{Supplementary Table 1}}). At $l_{\max} = 2$ and $l_{\max} = 3$, EMBRACE takes 0.86 and 2.78~ms per evaluation versus 1.83 and 6.45~ms for e3nn\citegroup{\cnum{d0p189}{34}}. It also uses less peak memory than e3nn and runs 2.5-6.8 times faster than the tested TACE and CarNet implementations. As these Cartesian implementations use PyTorch operations without dedicated tensor product kernels, we apply torch.compile to compare them with the specialized spherical CUDA kernels in cuEquivariance\citegroup{\cnum{d0p190}{35}}. This reduces EMBRACE latency to 0.175 and 0.847~ms per evaluation, yielding 4.3- and 2.6-fold speedups over cuEquivariance. Peak GPU memory is lower at $l_{\max} = 2$ (0.192 versus 0.245~GB) and comparable at $l_{\max} = 3$ (0.476 versus 0.462~GB). Relative to the compiled TACE and CarNet implementations, speedups are 9.0- to 18.9-fold. To isolate factorization, we benchmark the factorized kernel against direct contraction on identical Cartesian tensor product paths, obtaining up to a 5.7-fold speedup (\textcolor{preprintaccent}{\textbf{Supplementary Fig. 1}}). Benchmark definitions and timing protocols are provided in \hyperlink{d0p85}{\textbf{Methods}} and \textcolor{preprintaccent}{\textbf{Supplementary Note 2}}.

We examine the cost of extending angular resolution through invariant projections at fixed $l_{\mathrm{cut}}$ (\hyperlink{d0p34}{\textbf{Fig. 2f}} and \textcolor{preprintaccent}{\textbf{Supplementary Table 2}}). With $l_{\mathrm{cut}} = 2$, increasing $l_{\max}$ from 2 to 4 raises latency from 0.86 to 1.11~ms per evaluation and peak GPU memory from 0.456 to 0.493~GB, whereas both increase sharply for full e3nn tensor products. At $l_{\max} = 3$, forward coupling and scatter aggregation take 6.45~ms with full spherical tensor products in e3nn, 2.78~ms with full factorized Cartesian tensor products in EMBRACE and 0.95~ms with hybrid coupling at $l_{\mathrm{cut}} = 2$. At $l_{\max} = 4$, the hybrid kernel runs 17.5 times faster and uses 6.4 times less peak GPU memory than the full e3nn kernel.

Predictive accuracy of the hybrid architecture is evaluated on 3-(benzyloxy)pyridin-2-amine (3BPA), a flexible drug-like molecule with three rotatable bonds\citegroup{\cnum{d0p191}{36}}. EMBRACE is trained on configurations sampled at 300~K and tested on independent configurations at 300, 600 and 1,200~K. EMBRACE with $l_{\mathrm{cut}} = 2$ and $l_{\max} = 4$ achieves force RMSE close to that of the full tensor product model with $l_{\max} = 3$ in less than a quarter of the time per energy and force evaluation (\hyperlink{d0p34}{\textbf{Fig. 2e}} and \textcolor{preprintaccent}{\textbf{Supplementary Table 3}}). Compared with the full model with $l_{\max} = 2$, the hybrid model reduces force RMSE at all three temperatures. At fixed $l_{\mathrm{cut}} = 2$, increasing $l_{\max}$ from 3 to 4 further improves force accuracy at elevated temperatures, while restricting tensor products to $l_{\mathrm{cut}} = 1$ gives larger errors. The tested models benefit from additional angular information through invariant projections and from retaining tensor product interactions up to $l_{\mathrm{cut}} = 2$.

\begin{figure}[htbp]
\dest{d0p47}\pdfbookmark[3]{Figure 3}{Figure3}\centering
\includegraphics[width=0.725\linewidth,height=0.615\textheight,keepaspectratio]{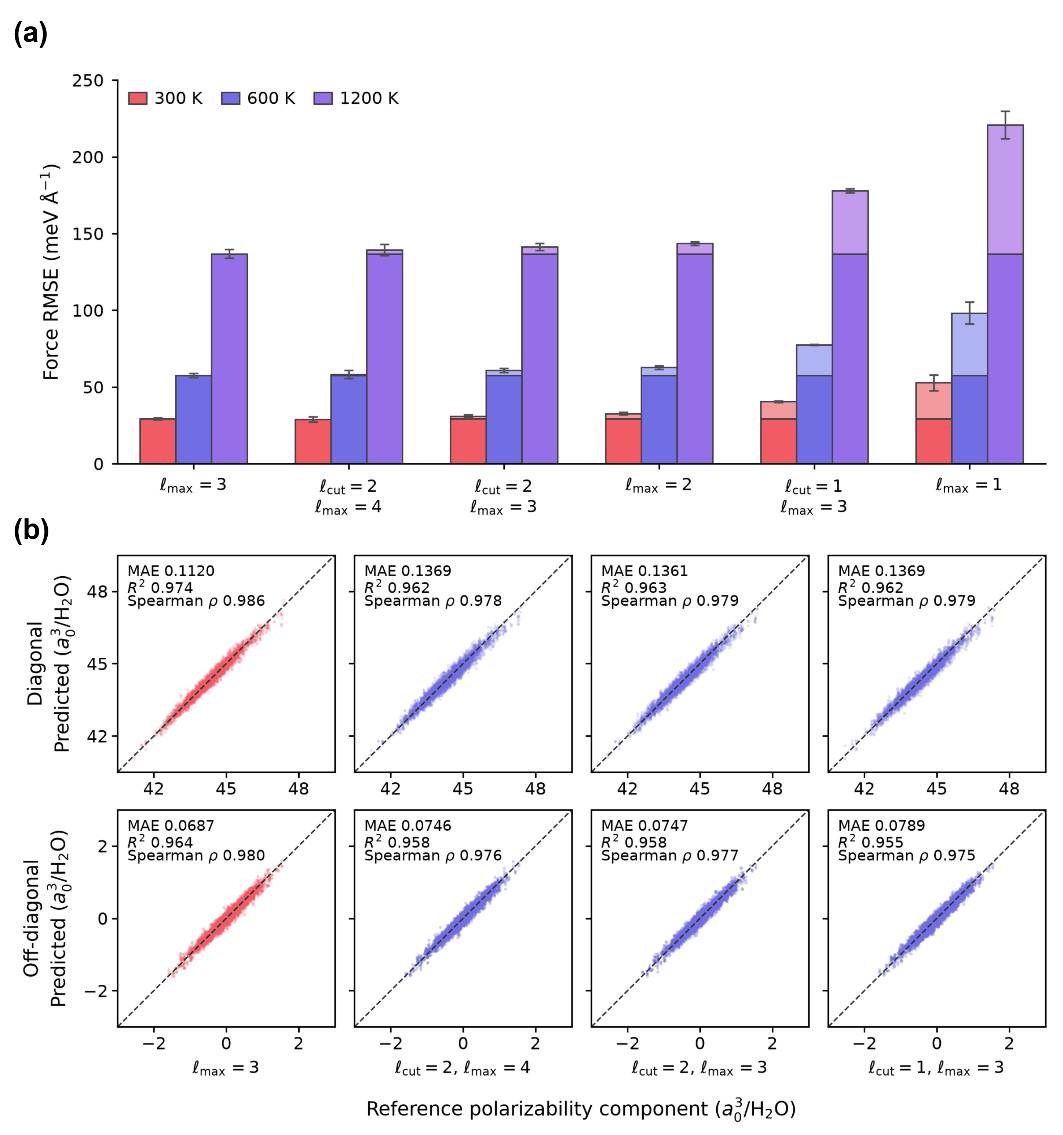}
\ppcaption{\textbf{Figure 3. Prediction accuracy of} \textbf{NequIP} \textbf{with different coupling strategies.} \textbf{a} Force RMSE on 3BPA. Bars and error bars show means and sample standard deviations over three training seeds. \textbf{b} Predicted and reference diagonal (top) and off-diagonal (bottom) components of the liquid-water polarizability tensor.}
\end{figure}

To assess its applicability to another architecture, we incorporate hybrid coupling into NequIP\citegroup{\cnum{d0p176}{21}}. On 3BPA, the hybrid model with $l_{\mathrm{cut}} = 2$ and $l_{\max} = 4$ approaches the force RMSE of full tensor products at $l_{\max} = 3$ at all three temperatures (\hyperlink{d0p47}{\textbf{Fig. 3a}}). For tensorial properties, we train NequIP to predict the effective polarizability tensor of liquid water\citegroup{\cnum{d0p192}{37}}. Because this symmetric tensor contains both an isotropic $(l = 0)$ component and a traceless $(l = 2)$ component, its prediction tests whether hybrid coupling retains the directional information needed for an anisotropic response. All three hybrid models accurately reproduce both diagonal and off-diagonal components of the polarizability tensor, achieving R\textsuperscript{2} values above 0.95 in both cases (\hyperlink{d0p47}{\textbf{Fig. 3b}}).

We examine whether force accuracy in EMBRACE and NequIP depends on how angular information at higher $l$ enters a message. In truncated tensor products, the additional paths use higher-$l$ spherical harmonics to update non-scalar atomic features, while our hybrid models form scalar messages by projecting local environment features onto spherical harmonics with the same $l$. On 3BPA, hybrid coupling generally yields lower force errors than truncated tensor products and adding the non-scalar updates to the hybrid layer typically reduces errors further, highlighting the complementary roles of the two pathways. All three coupling variants at $\left( l_{\mathrm{cut}} = 2 \right)$ and $\left( l_{\max} = 4 \right)$ give a 4.7- to 6.8-fold speedup in energy and force evaluation over full tensor products at $\left( l_{\max} = 3 \right)$ in EMBRACE (\textcolor{preprintaccent}{\textbf{Supplementary Note 3}}). The NequIP implementations and training protocols are described in \textcolor{preprintaccent}{\textbf{Supplementary Notes 4}} and \textcolor{preprintaccent}{\textbf{5}}, respectively.

\Needspace{6\baselineskip}\subsection{Generalization across LiPS Compositions and Densities}

\begin{figure}[htbp]
\dest{d0p52}\pdfbookmark[3]{Figure 4}{Figure4}\centering
\includegraphics[width=0.99\linewidth,height=0.7\textheight,keepaspectratio]{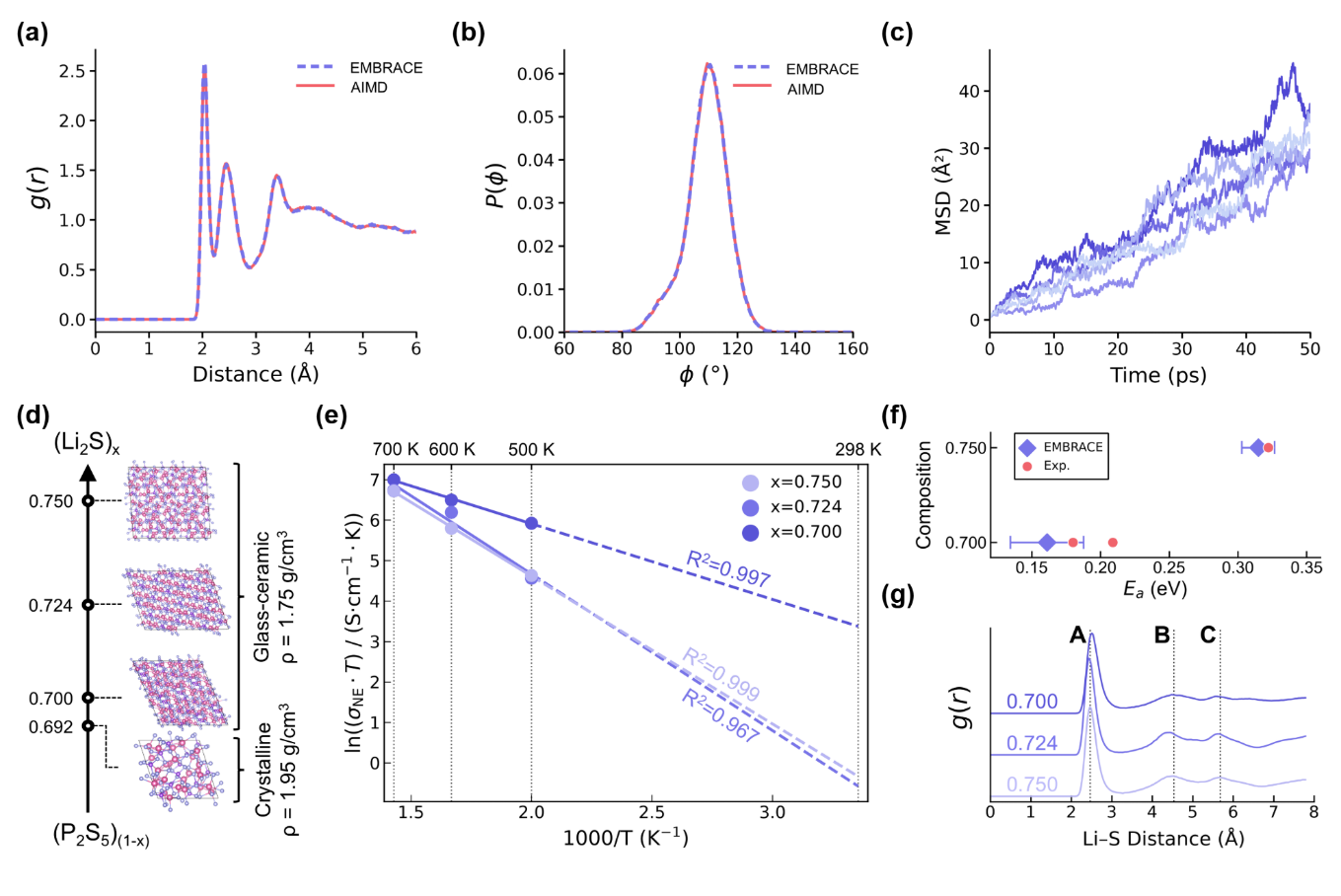}
\ppcaption{\textbf{Figure 4. Structural and transport properties of bulk} \textbf{LiPS}\textbf{.} \textbf{a} Total radial distribution functions and \textbf{b} S-P-S angular distributions from EMBRACE and reference AIMD trajectories. \textbf{c} Li\textsuperscript{+} mean squared displacement in five independent 50~ps EMBRACE trajectories. \textbf{d} Crystalline training structure and glass-ceramic structures used to test extrapolation across composition and density in (Li\textsubscript{2}S)\textsubscript{x}(P\textsubscript{2}S\textsubscript{5})\textsubscript{1\ensuremath{-}x}. \textbf{e} Arrhenius plots of Nernst-Einstein ionic conductivity for x = 0.750, 0.724 and 0.700 from three distinct starting structures per composition. \textbf{f} Activation energies obtained from the Arrhenius fits, compared with reported experimental values\citegroup{\cnum{d0p196}{41},\cnum{d0p197}{42}}. Horizontal error bars show the sample standard deviation of activation energies fitted separately for three starting structures per composition. \textbf{g} Li-S radial distribution functions. Dashed lines indicate experimental reference peak positions\citegroup{\cnum{d0p194}{39}}.}
\end{figure}

We next assess whether these computational gains translate into efficient MD simulations while maintaining accuracy beyond the training conditions. We benchmark EMBRACE on crystalline lithium phosphorus sulfide (LiPS), a superionic lithium conductor\citegroup{\cnum{d0p176}{21},\cnum{d0p193}{38}}. EMBRACE achieves a force MAE of 2.6~meV~Å\textsuperscript{\ensuremath{-}}\textsuperscript{1}, second only to GemNet-T at 1.3~meV~Å\textsuperscript{\ensuremath{-}}\textsuperscript{1} (\hyperlink{d0p55}{\textbf{Table 2}}). On an NVIDIA V100 GPU, EMBRACE runs at 18.8~frames~s\textsuperscript{\ensuremath{-}}\textsuperscript{1}, faster than GemNet-T at 16.9~frames~s\textsuperscript{\ensuremath{-}1} and NequIP at 8.2~frames~s\textsuperscript{\ensuremath{-}1}~\citegroup{\cnum{d0p193}{38}}. With torch.compile, its speed reaches 66.9~frames~s\textsuperscript{\ensuremath{-}}\textsuperscript{1}, faster than DeepPot-SE at 66.1~frames~s\textsuperscript{\ensuremath{-}}\textsuperscript{1} but with a substantially lower force MAE (2.6 versus 40.5~meV~Å\textsuperscript{\ensuremath{-}}\textsuperscript{1}).

\begin{table}[htbp]
\dest{d0p55}\pdfbookmark[3]{Table 2}{Table2}\tcaption{\textbf{Table 2. Force accuracy, MD stability and simulation speed on} \textbf{LiPS}\textbf{.}}
\begingroup\renewcommand{\small}{\fontsize{8.7}{10.7}\selectfont}\small \setlength{\tabcolsep}{2.6pt}\renewcommand{\arraystretch}{1.38}
\begin{adjustbox}{max width=\linewidth,center}
\begin{tabular}{>{\centering\arraybackslash}m{122pt}>{\centering\arraybackslash}m{79pt}>{\centering\arraybackslash}m{78pt}>{\centering\arraybackslash}m{79pt}}
\toprule
\textbf{Model} & \textbf{Forces} & \textbf{Stability} & \textbf{Speed} \\
\midrule
DeepPot-SE & 40.5 & 4(3) & 66.1 \\
SchNet & 28.8 & 50 & 35.2 \\
DimeNet++ & 3.2 & 48(4) & 14.8 \\
PaiNN & 11.7 & 50 & 75.7 \\
SphereNet & 8.3 & 50 & 18.1 \\
ForceNet & 12.8 & 26(8) & 72.1 \\
GemNet-T & 1.3 & 50 & 16.9 \\
NequIP & 3.7 & 50 & 8.2 \\
CAMP & 3.6 & 50 & - \\
EMBRACE & 2.6 & 50 & 18.8 (66.9) \\
\bottomrule
\end{tabular}
\end{adjustbox}
\endgroup
\tlegend{Force MAEs are reported in meV~Å\textsuperscript{\ensuremath{-}1}, stability in ps and speed in frames~s\textsuperscript{\ensuremath{-}1}. Baseline results are taken from ref. \citegroup{\cnum{d0p193}{38}} and the CAMP paper\citegroup{\cnum{d0p183}{28}}. Parenthetical values denote standard deviations for stability and compiled execution speeds for EMBRACE.}
\end{table}

Low force errors alone do not ensure stable MD or accurate structural and dynamical properties\citegroup{\cnum{d0p193}{38}}. We evaluate EMBRACE over five independent 50~ps trajectories at 520~K, all of which remain stable (\hyperlink{d0p85}{\textbf{Methods}}). The total radial distribution and S-P-S angular distribution closely reproduce the AIMD references (\hyperlink{d0p52}{\textbf{Fig. 4a,b}}). The Li mean squared displacement grows approximately linearly with time, consistent with diffusive transport (\hyperlink{d0p52}{\textbf{Fig. 4c}}). The Li diffusion coefficient from the benchmark protocol is (1.09 \ensuremath{\pm} 0.09) \ensuremath{\times} 10\textsuperscript{\ensuremath{-}9} $m^{2}\, s^{- 1}$, close to the AIMD reference of 1.35 \ensuremath{\times} 10\textsuperscript{\ensuremath{-}9} $m^{2}\, s^{- 1}$~\citegroup{\cnum{d0p193}{38}}.

\newpage
The diversity of local environments in amorphous phases\citegroup{\cnum{d0p194}{39}} challenges potentials trained on crystals\citegroup{\cnum{d0p195}{40}}. We apply the crystalline LiPS model trained at Li\textsubscript{2}S molar fraction \textit{x} = 0.692 and density 1.95 g~cm\textsuperscript{\ensuremath{-}3} to glass ceramics at a lower density of 1.75 g~cm\textsuperscript{\ensuremath{-}3} and \textit{x} = 0.700, 0.724 and 0.750 (\hyperlink{d0p52}{\textbf{Fig. 4d}}). For each composition, we run three 50~ps trajectories at each of 500, 600 and 700~K and check diffusion estimates over runs of up to 200~ps (\textcolor{preprintaccent}{\textbf{Supplementary Fig. 2}}). The Nernst-Einstein conductivities follow approximately Arrhenius behavior (\hyperlink{d0p52}{\textbf{Fig. 4e}}), with activation energies of 0.161, 0.333 and 0.315~eV, respectively. Experimental values are 0.180 and 0.209~eV at \textit{x} = 0.700\,\citegroup{\cnum{d0p196}{41}} and 0.322~eV at \textit{x} = 0.750\,\citegroup{\cnum{d0p197}{42}} (\hyperlink{d0p52}{\textbf{Fig. 4f}}). The Li-S radial distributions retain the principal features at experimental positions A to C (\hyperlink{d0p52}{\textbf{Fig. 4g}})\citegroup{\cnum{d0p194}{39},\cnum{d0p198}{43}} across the three compositions (\textcolor{preprintaccent}{\textbf{Supplementary Note 6}}).

\Needspace{6\baselineskip}\subsection{Conformational Generalization in Ac-Ala3-NHMe}

We evaluate conformational generalization for Ac-Ala\textsubscript{3}-NHMe, a 42-atom alanine peptide, using a 500~K ab initio MD trajectory\citegroup{\cnum{d0p199}{44}}. Following previous work\citegroup{\cnum{d0p200}{45}}, we train models on the complete dataset and folded or unfolded subsets defined by the maximum heavy-atom distance (\hyperlink{d0p61}{\textbf{Fig. 5a}}), testing interpolation and conformational transfer. To further compare EMBRACE with a model designed for scalability, we train the strictly local equivariant potential Allegro\citegroup{\cnum{d0p201}{46}} on the same splits (\textcolor{preprintaccent}{\textbf{Supplementary Note 5}}). EMBRACE achieves a force MAE of 11.26~meV~Å\textsuperscript{\ensuremath{-}1} on the complete dataset, close to MACE at 8.67~meV~Å\textsuperscript{\ensuremath{-}1} and below Allegro at 15.18~meV~Å\textsuperscript{\ensuremath{-}1}. On both subsets, EMBRACE again approaches MACE force accuracy and outperforms the other models (\hyperlink{d0p61}{\textbf{Fig. 5d}} and \textcolor{preprintaccent}{\textbf{Supplementary Table 4}}). On a single NVIDIA A100 GPU, a 1~ns trajectory takes 10.4~h with EMBRACE and 12.0~h with Allegro, compared with 34.4~h for MACE.\citegroup{\cnum{d0p200}{45}} With lower error and shorter runtime than Allegro, EMBRACE extends the Pareto front (\hyperlink{d0p61}{\textbf{Fig. 5b}}). With torch.compile, EMBRACE takes 2.2~h~ns\textsuperscript{\ensuremath{-}1} (\textcolor{preprintaccent}{\textbf{Supplementary Table 5}}), comparable with 2.4~h~ns\textsuperscript{\ensuremath{-}1} for sGDML and 1.4~h~ns\textsuperscript{\ensuremath{-}1} for SO3KRATES\citegroup{\cnum{d0p200}{45}}.

EMBRACE and Allegro models trained on the complete, folded-only and unfolded-only datasets each completed 12 stable, independent 1~ns trajectories at 300 and 500~K. sGDML and SO3KRATES fail under some conditions\citegroup{\cnum{d0p200}{45}} (\hyperlink{d0p61}{\textbf{Fig. 5e}} and \textcolor{preprintaccent}{\textbf{Supplementary Table 6}}). At 500~K, we compare Ramachandran distributions from each EMBRACE model with AIMD. All three EMBRACE models recover the dominant conformational regions sampled by AIMD (\hyperlink{d0p61}{\textbf{Fig. 5c}}). \clearpage
\noindent\begin{minipage}{\linewidth}
\dest{d0p61}\pdfbookmark[3]{Figure 5}{Figure5}\centering
\includegraphics[width=0.97\linewidth,height=0.75\textheight,keepaspectratio]{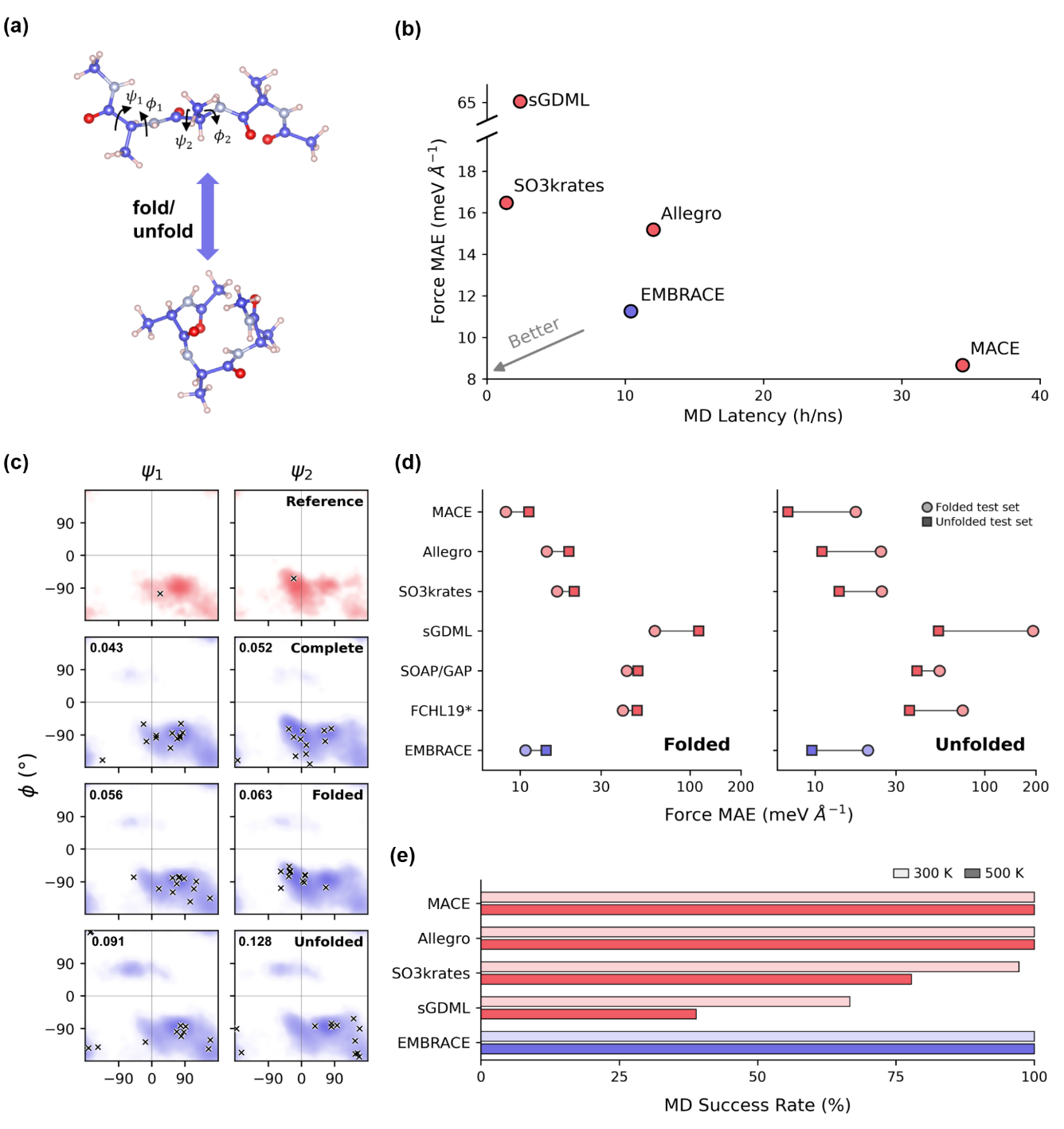}
\ppcaption{\textbf{Figure 5. Conformational generalization for Ac}\textbf{-}\textbf{Ala}\textbf{\textsubscript{3}}\textbf{-}\textbf{NHMe.} \textbf{a} Folded and unfolded conformations and their backbone dihedral angles. \textbf{b} Force MAE on the complete test set versus wall-clock time per nanosecond of MD on a single NVIDIA A100 GPU. \textbf{c} Ramachandran distributions obtained from the reference AIMD trajectory\citegroup{\cnum{d0p199}{44}} and the first 85~ps of 12 trajectories at 500~K for each EMBRACE training set. Crosses mark the AIMD initial conformation and the 12 starting conformations for each model. Numbers in the upper left corners indicate the Jensen-Shannon divergence from the corresponding AIMD reference distribution. \textbf{d} Force MAE of models trained on folded or unfolded structures and tested on folded and unfolded test sets. \textbf{e} Percentage of 1~ns MD simulations completed at 300 and 500~K, pooled across the three training sets. Results for models other than EMBRACE and Allegro are taken \mbox{from ref. \citegroup{\cnum{d0p200}{45}}.}}
\end{minipage}\par\medskip

The Jensen-Shannon divergence (JSD) from the AIMD reference is lowest for the complete model, followed by the folded and unfolded models for both dihedral pairs. These results demonstrate conformational generalization with force accuracy close to MACE and stable MD at substantially lower computational cost, including models trained on folded or unfolded structures alone. The MD stability criteria and conformational sampling protocol are in \hyperlink{d0p85}{\textbf{Methods}}.

\FloatBarrier\Needspace{6\baselineskip}\subsection{Extending EMBRACE toward a Universal MLIP for Materials}

\begin{figure}[htbp]
\dest{d0p66}\pdfbookmark[3]{Figure 6}{Figure6}\centering
\includegraphics[width=0.462\linewidth,height=0.60\textheight,keepaspectratio]{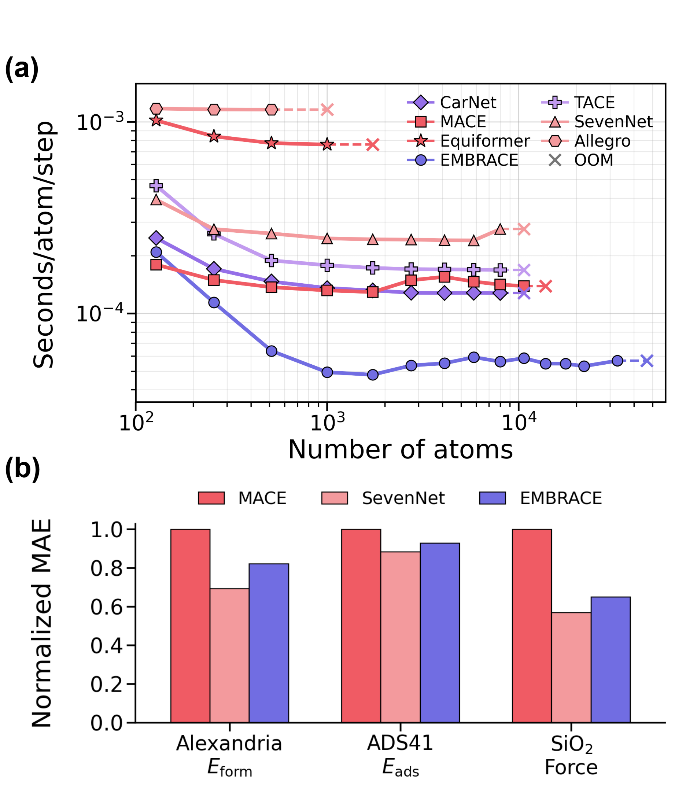}
\ppcaption{\textbf{Figure 6. Scaling and benchmark accuracy of EMBRACE as a universal interatomic potential.} \textbf{a} Time per MD step per atom as a function of system size for EMBRACE and reference universal interatomic potentials. Crosses indicate the first tested system sizes that exceed GPU memory. \textbf{b} Normalized MAE of MACE, SevenNet, and EMBRACE for Alexandria formation energies, ADS41 adsorption energies, and SiO\textsubscript{2} forces.}
\end{figure}

We extend EMBRACE to a universal model spanning 89 elements with 4.45 million parameters. EMBRACE is trained on combined MatPES and MP-ALOE r\textsuperscript{2}SCAN datasets, with over 1.2 million configurations spanning near- and far-from-equilibrium environments\citegroup{\cnum{d0p202}{47},\cnum{d0p203}{48}}. For comparisons using the same training data, we use a pretrained MACE model\citegroup{\cnum{d0p203}{48}} and a SevenNet\citegroup{\cnum{d0p204}{49}} model trained in this work. Scaling comparisons additionally include representative models\citegroup{\cnum{d0p201}{46},\cnum{d0p205}{50}} trained on the similarly sized MPtrj dataset\citegroup{\cnum{d0p206}{51}} and Cartesian universal models from previous works\citegroup{\cnum{d0p181}{26},\cnum{d0p185}{30}}. We benchmark scaling on silicon supercells using a single RTX PRO 6000 Blackwell GPU (\hyperlink{d0p66}{\textbf{Fig. 6a}}). EMBRACE achieves the shortest MD step times at most system sizes, with several-fold speedups over MACE, SevenNet, and Cartesian models and more than an order of magnitude over Allegro and EquiformerV3. Its nearly constant time per atom per step indicates approximately linear scaling. It handles the largest tested systems, completing simulations of up to 32,768 Si atoms before encountering an out-of-memory error at the next tested size of 46,656 atoms. Timing protocols are described in \hyperlink{d0p85}{\textbf{Methods}}, SevenNet training in \textcolor{preprintaccent}{\textbf{Supplementary Note 5}} and scaling benchmarks with acceleration in \textcolor{preprintaccent}{\textbf{Supplementary Fig.} \textbf{3}}.

We compare static benchmark accuracy using SCAN formation energies from Alexandria\citegroup{\cnum{d0p207}{52}}, r\textsuperscript{2}SCAN molecule-metal surface adsorption energies from ADS41\,\citegroup{\cnum{d0p208}{53},\cnum{d0p209}{54}} and forces from the SiO\textsubscript{2} dataset\citegroup{\cnum{d0p210}{55},\cnum{d0p211}{56}}, at levels of theory close or identical to those used for training. EMBRACE achieves lower MAEs than MACE across all three benchmarks and approaches the accuracy of SevenNet while providing substantially faster MD simulations (\hyperlink{d0p66}{\textbf{Fig. 6a,b}}). Absolute MAEs, including those for other models trained on MatPES-r\textsuperscript{2}SCAN\citegroup{\cnum{d0p202}{47}} (CHGNet\citegroup{\cnum{d0p206}{51}}, VMD\citegroup{\cnum{d0p212}{57}} and TensorNet\citegroup{\cnum{d0p184}{29}}), are provided in \textcolor{preprintaccent}{\textbf{Supplementary Table 7}}.

\clearpage
At ambient pressure, zirconia transforms from monoclinic to tetragonal near 1,400~K and then to cubic near 2,500~K on heating (\hyperlink{d0p70}{\textbf{Fig. 7a,c}}). Small errors in the relative energies of competing polymorphs can produce a spurious intermediate phase absent from the experimental heating sequence\citegroup{\cnum{d0p213}{58}}. We simulate both transitions by heating a 1,500-atom zirconia cell from 10~K to 3,000~K over 1.5~ns with each model. Measured step times translate into 5.4 days with MACE and 10.5 days with SevenNet, compared with 2.1 days with EMBRACE on an RTX PRO 6000 Blackwell GPU. With model-specific acceleration, only EMBRACE completes the trajectory in under one day (\hyperlink{d0p70}{\textbf{Fig. 7b}}).

\noindent\begin{minipage}{\linewidth}
\dest{d0p70}\pdfbookmark[3]{Figure 7}{Figure7}\centering
\includegraphics[width=0.865\linewidth,height=0.71\textheight,keepaspectratio]{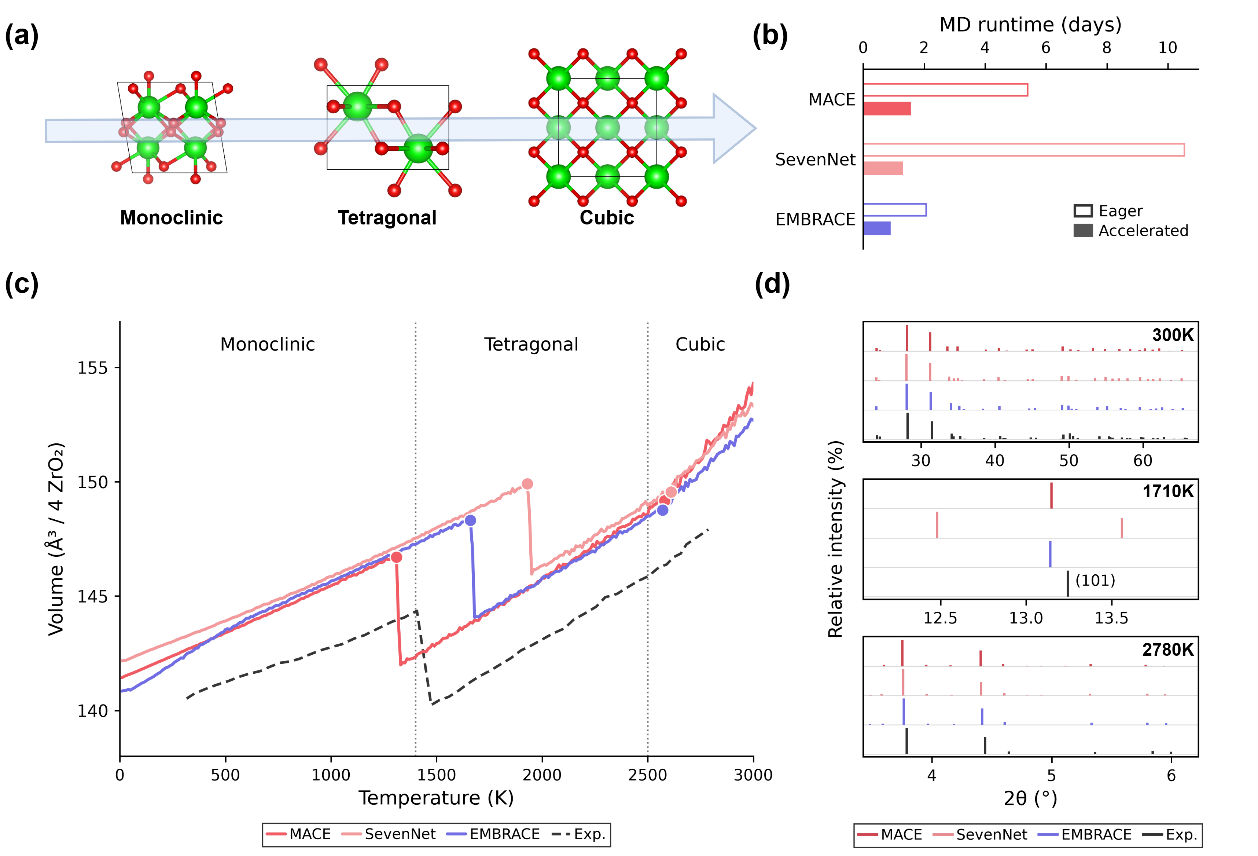}
\ppcaption{\textbf{Figure 7. Solid-state phase transitions during zirconia heating.} \textbf{a} Monoclinic, tetragonal and cubic crystal structures of ZrO\textsubscript{2}. \textbf{b} MD runtime for a 1,500-atom zirconia cell. MACE and SevenNet are accelerated with cuEquivariance and FlashTP, respectively. \textbf{c} Volume per four ZrO\textsubscript{2} formula units during heating. Circles mark the temperature and volume at the onset of each transition. Vertical dotted lines indicate the experimental transition temperatures\citegroup{\cnum{d0p213}{58}}. \textbf{d} Powder X-ray diffraction peaks from MD and experiment\citegroup{\cnum{d0p214}{59},\cnum{d0p215}{60},\cnum{d0p216}{61}}.}
\end{minipage}\par\medskip

The volume drop at the monoclinic-to-tetragonal transition begins at 1,310~K with MACE, 1,660~K with EMBRACE and 1,930~K with SevenNet (\hyperlink{d0p70}{\textbf{Fig. 7c}}). We compare the simulated powder diffraction patterns with experimental patterns for the three phases\citegroup{\cnum{d0p214}{59},\cnum{d0p215}{60},\cnum{d0p216}{61}} (\hyperlink{d0p70}{\textbf{Fig. 7d}}). At 1,710~K, EMBRACE and MACE give a single peak near the experimental tetragonal (101) reflection. Only SevenNet retains the monoclinic doublet despite having the lowest errors on all three static benchmarks, underscoring that static accuracy alone does not govern finite-temperature transition dynamics. The models agree more closely on the transition to cubic symmetry, with the loss of tetragonal oxygen order beginning at 2,570~K for EMBRACE, 2,580~K for MACE and 2,610~K for SevenNet (\textcolor{preprintaccent}{\textbf{Supplementary Fig.} \textbf{4}}).

Four applications further assess whether EMBRACE can describe both collective thermal motion and processes that drive atoms far from equilibrium, including large deformation, combustion and energetic impacts (\hyperlink{d0p74}{\textbf{Fig. 8}}). Tensile loading of amorphous silica probes the response from elasticity to large deformation, producing a stress maximum followed by softening at 300~K (\hyperlink{d0p74}{\textbf{Fig. 8a}}). The predicted Young's modulus is 75.9~GPa, close to the reported 72.3~GPa\citegroup{\cnum{d0p217}{62}}. The elastic response also agrees closely with an experimental stress-strain relation over 0-6\% strain (\textcolor{preprintaccent}{\textbf{Supplementary Fig.} \textbf{5}}). A peak engineering stress reaches 13.1~GPa at an engineering strain of 18.2\% (\hyperlink{d0p74}{\textbf{Fig. 8b}}), comparable to an experimental strength of 11.0~\ensuremath{\pm}~2.4~GPa and a median failure strain of 17\% for pristine silica glass fibers tested at room temperature\citegroup{\cnum{d0p218}{63},\cnum{d0p219}{64}}.

\clearpage
\noindent\begin{minipage}{\linewidth}
\dest{d0p74}\pdfbookmark[3]{Figure 8}{Figure8}\centering
\includegraphics[width=0.895\linewidth,height=0.73\textheight,keepaspectratio]{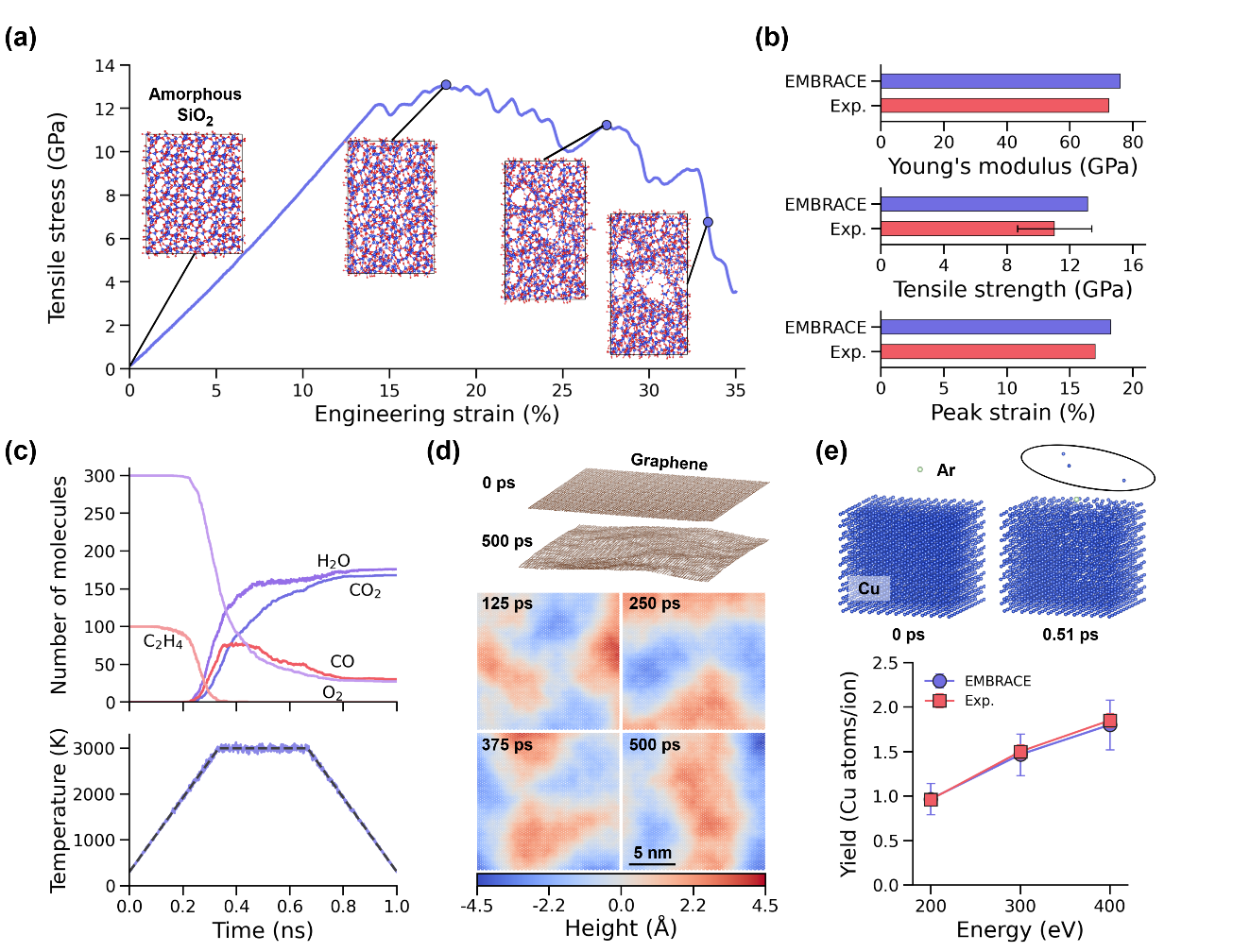}
\ppcaption{\dest{d0p75}\textbf{Figure 8. Applications of EMBRACE to atomistic simulations.} \textbf{a} Engineering stress-strain response of amorphous SiO\textsubscript{2} with representative configurations. \textbf{b} Young's modulus, tensile strength and peak strain of amorphous silica from MD at 300~K and room-temperature experiments\citegroup{\cnum{d0p217}{62},\cnum{d0p218}{63},\cnum{d0p219}{64}}. The error bar for the experimental tensile strength represents the standard deviation of measurements. \textbf{c} Molecular populations during ethylene combustion under the predefined temperature profile. \textbf{d} Graphene rippling over 500~ps, with configurations and surface-height maps. \textbf{e} Ar-ion impact on Cu and sputtering yield at 200, 300 and 400~eV in comparison with experimental values\citegroup{\cnum{d0p225}{70}}. Error bars show the standard error of the mean over 30 independent impacts per energy.}
\end{minipage}\par\medskip

To assess transferability to reactive molecular systems, we simulate combustion of 100 ethylene and 300 oxygen molecules over a 1~ns heating, holding and cooling cycle reaching 3,000~K (\hyperlink{d0p74}{\textbf{Fig. 8c}}). Molecular populations averaged over three trajectories show consumption of the reactants as CO\textsubscript{2} and H\textsubscript{2}O accumulate alongside transient CO formation. Despite being trained on materials data, EMBRACE maintains stable molecular dynamics at high temperature and reproduces the major combustion products without further fine-tuning.

Thermally induced rippling is a characteristic feature of graphene, with implications for its mechanical response and electronic properties\citegroup{\cnum{d0p220}{65},\cnum{d0p221}{66}}. An initially flat, suspended sheet of 8,640 atoms develops intrinsic ripples during a 500~ps simulation at 300~K (\hyperlink{d0p74}{\textbf{Fig. 8d}}). The displayed configurations show peak-to-peak height variations of 0.60-0.76~nm, comparable in scale to the out-of-plane deformations of up to 1~nm reported for suspended graphene experiments\citegroup{\cnum{d0p222}{67}}. The root mean square local inclination is 4.95\textdegree{}, close to the experimental estimate of 5\textdegree{}\,\citegroup{\cnum{d0p223}{68}}. The corresponding local-inclination analysis is provided in \textcolor{preprintaccent}{\textbf{Supplementary Fig.} \textbf{6}}.

Finally, we examine Ar-ion sputtering of Cu, a collision-driven surface process relevant to the deposition of metal interconnects in semiconductor manufacturing\citegroup{\cnum{d0p224}{69}} (\hyperlink{d0p74}{\textbf{Fig. 8e}}). At 200, 300 and 400~eV, mean predicted yields of 0.97, 1.47 and 1.80 Cu atoms per incident ion closely match experimental yields at normal incidence of 0.96, 1.50 and 1.85\,\citegroup{\cnum{d0p225}{70}}. The comparison captures both the magnitude of the yields and their increase with incident energy. Simulation protocols are described in \textbf{Methods,} with property definitions and additional analyses in \textcolor{preprintaccent}{\textbf{Supplementary Note 7}} and \textcolor{preprintaccent}{\textbf{Supplementary Fig.} \textbf{7}}.

\FloatBarrier\section{Discussion}

EMBRACE separates equivariant acceleration into two distinct components: an exact algebraic factorization of retained low-$l$ Cartesian tensor products which leaves the equivariant map unchanged, and a hybrid coupling scheme that shifts higher-$l$ angular resolution into invariant projections. Within the same layer, higher-degree invariant projections can also operate alongside truncated tensor products, supplying scalar messages while non-scalar atomic features are updated concurrently. Extending hybrid coupling to NequIP shows that this coupling strategy transfers beyond EMBRACE, including for tensorial targets. Across molecular and materials benchmarks, these choices sustain accurate, fast and stable MD under extrapolation and at the scale of a universal potential.

Despite these advantages, EMBRACE has several limitations. Its factorized tensor products use standard PyTorch operations and lack dedicated GPU kernels. Hardware-aware kernels in cuEquivariance, FlashTP and OpenEquivariance\citegroup{\cnum{d0p190}{35},\cnum{d0p226}{71},\cnum{d0p227}{72}} accelerate spherical tensor products through GPU-specific optimization. More recently, FlashCart introduced fused Triton kernels for tensor products and their derivatives in independent Cartesian components\citegroup{\cnum{d0p228}{73}}, whereas we derive an exact factorization by exploiting the common dependence of distinct coupling paths on a single edge direction. Integrating this factorization into such kernels could improve GPU utilization and translate its computational savings into further gains in simulation speed.

In addition, EMBRACE is limited to information within its effective receptive field and does not explicitly account for long-range electrostatics\citegroup{\cnum{d0p229}{74},\cnum{d0p230}{75}}, responses to applied electric fields\citegroup{\cnum{d0p231}{76}} or interfacial charge redistribution\citegroup{\cnum{d0p232}{77},\cnum{d0p233}{78}}. To address such effects in ionic systems\citegroup{\cnum{d0p234}{79}}, biomolecular complexes\citegroup{\cnum{d0p235}{80}} and electrochemical interfaces\citegroup{\cnum{d0p236}{81}}, recent approaches use equivariant features to construct atomic multipoles and describe polarization\citegroup{\cnum{d0p231}{76},\cnum{d0p237}{82}}. Extending EMBRACE with such explicit electrostatics and charge-dependent representations could address these limitations.

Taken together, our results show that equivariant MLIPs need not choose between retaining tensor product coupling and scaling efficiently to higher angular resolution. Treating the allocation of coupling pathways across angular degrees and their algebraic formulation as complementary levers offers a practical route to faster, scalable atomistic simulations without sacrificing stability or local geometric fidelity.

\FloatBarrier\Needspace{12\baselineskip}\section{Methods}\dest{d0p85}

\Needspace{6\baselineskip}\subsection{Dataset}

The 3BPA dataset contains configurations of 3-(benzyloxy)pyridin-2-amine sampled at 300, 600 and 1,200~K\citegroup{\cnum{d0p191}{36}}, with 450 and 50 structures sampled at 300~K used for training and validation, respectively.

For liquid-water polarizability prediction, we used 1,000 configurations of 32 water molecules sampled from path-integral simulations at room temperature\citegroup{\cnum{d0p192}{37}}, assigning 450, 50 and 500 structures to the training, validation and test sets, respectively.

The LiPS dataset contains 25,001 configurations of a periodic cell containing 83 atoms\citegroup{\cnum{d0p193}{38}}, divided into 19,000 training, 1,000 validation and 5,001 test structures.

For Ac-Ala\textsubscript{3}-NHMe, we used training, validation and test splits from a previous benchmark\citegroup{\cnum{d0p200}{45}}, with 1,000 training and 1,000 validation configurations for each of the complete, folded and unfolded models. The complete model was evaluated on a test set of 20,000 structures, and both remaining models were evaluated on separate folded and unfolded test sets containing 20,000 structures each\citegroup{\cnum{d0p200}{45}}. These conformational subsets were defined by a 10.06~Å threshold in the maximum distance between non-hydrogen atoms\citegroup{\cnum{d0p200}{45}}.

The universal model was trained on the combined MatPES and MP-ALOE datasets\citegroup{\cnum{d0p202}{47},\cnum{d0p203}{48}}, divided into 1,090,390 training, 60,357 validation and 60,692 test structures. External static benchmark datasets covered formation energies for 415,419 Alexandria structures\citegroup{\cnum{d0p207}{52}}, adsorption energies for 41 ADS41 reactions\citegroup{\cnum{d0p208}{53},\cnum{d0p209}{54}} and forces for 2,230 SiO\textsubscript{2} structures\citegroup{\cnum{d0p210}{55},\cnum{d0p211}{56}}.

\Needspace{6\baselineskip}\subsection{Model architecture}

EMBRACE is a graph neural network whose predicted energy is invariant under translations, rotations, reflections and permutations of identical atoms. Forces obtained as negative energy gradients consequently transform equivariantly under rotations and reflections. These symmetries are enforced through relative coordinates, permutation-invariant neighbor aggregation and equivariant operations with natural parity $p = ( - 1)^{l}$. We incorporate these constraints into four architectural components: atomic and geometric embeddings, hybrid equivariant message passing, many-body feature updates and an invariant energy readout. The following description uses the hybrid configuration with $l_{\mathrm{cut}} = 2$.

The atomic graph connects neighbors within the cutoff radius $r_{\mathrm{cut}}$, with learned species embeddings initializing the scalar features and all non-scalar features set to zero,

\begin{equation*}
\hypertarget{d0p95}{}x_{i}^{(0,0)} = e_{Z_{i}},\quad x_{i}^{(0,l)} = 0,\quad l > 0.\tag{8}
\end{equation*}

We use $t = 1,\ldots,T\ $to index interaction layers and $c = 1,\ldots,C$ to index feature channels. For each edge, $r_{ij}$ and ${\widehat{\mathbf{r}}}_{ij}$ denote the interatomic distance and unit direction vector, respectively, and the distance is expanded in a trainable Bessel basis,

\begin{equation*}
\hypertarget{d0p97}{}\phi_{n}(r) = \sqrt{\frac{2}{r_{\mathrm{cut}}}}\frac{\sin\left( \omega_{n}r \right)}{r},\tag{9}
\end{equation*}

with frequencies initialized to $\omega_{n} = n\pi/r_{\mathrm{cut}}$. A polynomial cutoff brings the radial filters and their first derivatives smoothly to zero at $r_{\mathrm{cut}}$ so that the energy and forces remain continuous as atoms enter or leave the neighborhood.

At each interaction layer, RMS normalization rescales the incoming features using the root mean square of their channel norms, followed by a learned channelwise scale $\gamma_{c}^{(t,l)}$. These norms are the scalar magnitude, Euclidean norm and Frobenius norm for $l = 0,\ 1,\ 2$, respectively. The normalized features $\overline{\mathbf{x}}$ then undergo a learned linear transformation across channels, with a bias applied only to scalar features ($l = 0$) to preserve equivariance,

\begin{equation*}
\hypertarget{d0p100}{}H_{i,c}^{(t,l)} = \sum_{c' = 1}^{C}W_{cc'}^{(t,l)}{\overline{x}}_{i,c'}^{(t - 1,l)} + \delta_{l0}b_{c}^{(t)}.\tag{10}
\end{equation*}

The Cartesian branch uses factorized tensor products to couple neighboring features $\mathbf{H}$ with the unit direction vector. For an output $l \leq l_{\mathrm{cut}}$, the path set $\mathcal{P}_{l}$ contains pairs $\left( l_{1},{\ l}_{2} \right)$ within $0 \leq l_{1},l_{2} \leq l_{\mathrm{cut}}$ that satisfy $\left| l_{1} - l_{2} \right| \leq l \leq l_{1} + l_{2}$ and for which $l_{1} + l_{2} - l$ is an even integer, preserving natural parity. Shared contractions are reused across these paths, and their weighted contributions are combined before neighbor aggregation, allowing the final STF projection to be applied to the aggregated $l = 2$ features.

For $l_{\mathrm{cut}} < l \leq l_{\max}$, spherical atomic features are constructed at each layer from the normalized scalar features. The linearly transformed radial embedding is concatenated with the neighboring normalized scalar features and passed to an MLP, whose output is multiplied by the cutoff function to obtain coefficients $a_{ij,c}^{(t,l)}$ that weigh the normalized spherical harmonics,

\begin{equation*}
\hypertarget{d0p103}{}h_{i,c}^{(t,l)} = \frac{1}{\left\langle N \right\rangle}\sum_{j \in N(i)}a_{ij,c}^{(t,l)}Y^{(l)}\left( {\widehat{r}}_{ij} \right).\tag{11}
\end{equation*}

where $\left\langle N \right\rangle$ is the average neighbor count. For each degree included in the gate, the node-node projection in \hyperlink{d0p105}{Eq. (12)} uses a full Cartesian contraction (:) of the features in \hyperlink{d0p100}{Eq. (10)} at low degrees and an inner product over spherical components of the features in \hyperlink{d0p103}{Eq. (11)} at higher degrees. The node-edge projection in \hyperlink{d0p106}{Eq. (13)} uses the spherical features.

\begin{equation*}
\hypertarget{d0p105}{}u_{ij,c}^{(t,l)} = \begin{cases}
H_{i,c}^{(t,l)}:H_{j,c}^{(t,l)}, & 0 \leq l \leq l_{\mathrm{cut}}, \\
h_{i,c}^{(t,l)} \cdot h_{j,c}^{(t,l)}, & l_{\mathrm{cut}} < l \leq l_{\max}
\end{cases}.\tag{12}
\end{equation*}

\begin{equation*}
\hypertarget{d0p106}{}p_{ij,c}^{(t,l)} = h_{j,c}^{(t,l)} \cdot Y^{(l)}\left( {\widehat{r}}_{ij} \right),\ \ l_{\mathrm{cut}} < l \leq l_{\max}.\tag{13}
\end{equation*}

Both projections yield invariant scalars, allowing their outputs to be combined without converting between Cartesian and spherical bases. The node-node projections $u$ from both Cartesian and spherical features are concatenated over $l$ and passed to an MLP with a SiLU activation to obtain the gate $g_{ij,c}^{(t)}$ for each edge and channel. The node-edge projections $p$ use only spherical features with $l_{\mathrm{cut}} < l \leq l_{\max}$ and enter the scalar message through radial filters obtained from a separate MLP applied to the radial embedding.

Combining the Cartesian tensor products and spherical projections gives the hybrid message,

\begin{equation*}
\hypertarget{d0p109}{}m_{ij,c}^{(t,l)} = g_{ij,c}^{(t)}\left\lbrack \sum_{\left( l_{1},l_{2} \right) \in \mathcal{P}_{l}}w_{ij,c}^{\left( t;l_{1},l_{2},l \right)}\left\lbrack H_{j,c}^{\left( t,l_{1} \right)} \otimes_{\mathrm{Cart}}T^{\left( l_{2} \right)}\left( {\widehat{r}}_{ij} \right) \right\rbrack^{(l)}+ \delta_{l0}\sum_{l' = l_{\mathrm{cut}} + 1}^{l_{\max}}w_{ij,c}^{\left( t,l' \right)}p_{ij,c}^{\left( t,l' \right)} \right\rbrack.\tag{14}
\end{equation*}

Here, $w$ denotes the path-dependent radial filters, and $\delta_{l0}$ restricts the invariant-projection contribution to the $l = 0$ message. Aggregating these messages over neighbors gives the features $\mathbf{A}_{i}^{(t)}$,

\begin{equation*}
\hypertarget{d0p111}{}\mathbf{A}_{i}^{(t)} = \frac{1}{\left\langle N \right\rangle}\sum_{j \in N(i)}\mathbf{m}_{ij}^{(t)}.\tag{15}
\end{equation*}

The aggregated features $\mathbf{A}_{i}^{(t)}$ are then combined through repeated Cartesian tensor products and symmetric contractions to construct many-body features,

\begin{equation*}
\hypertarget{d0p113}{}B_{i,c}^{(t,l)} = \sum_{\nu = 1}^{\nu_{\max}}{\sum_{\eta \in \mathcal{P}_{\nu,l}}W_{\nu,Z_{i},c,\eta}^{(t,l)}}\left\lbrack \left( A_{i,c}^{(t)} \right)^{\otimes \nu} \right\rbrack_{\eta}^{(l)}.\tag{16}
\end{equation*}

The correlation order $\nu$ counts the copies of $A_{i,c}^{(t)}$ combined through Cartesian tensor products, with $\nu = 1,2,3$ corresponding to two-, three- and four-body feature constructions in the ACE body-order convention\citegroup{\cnum{d0p171}{16},\cnum{d0p177}{22}}. The index $\eta \in \mathcal{P}_{\nu,l}$ labels the retained tensor product couplings yielding output $l$, and the species-dependent weights $W_{1},{\ W}_{2}$ and $W_{3}$ combine their contributions within each channel. A linear combination of feature channels and an element-dependent residual connection then update the atomic features,

\begin{equation*}
\hypertarget{d0p115}{}x_{i,c}^{(t,l)} = \sum_{c' = 1}^{C}\left\lbrack W_{\mathrm{out},cc'}^{(t,l)}B_{i,c'}^{(t,l)} + W_{\mathrm{skip},Z_{i},cc'}^{(t,l)}x_{i,c'}^{(t - 1,l)} \right\rbrack + \delta_{l0}b_{Z_{i},c}^{(t)}.\tag{17}
\end{equation*}

The output weights mix the channels of the many-body features, and the species-dependent skip weights act on the features from the preceding layer, with the combined bias $b_{Z_{i},c}^{(t)}$ restricted to $l = 0$. Repeating this update propagates information between local environments and constructs many-body features at each layer.

Each interaction layer contributes to the atomic energy through an invariant readout of its updated features. At the final layer, the readout concatenates the scalar features with the channelwise Euclidean norms of the $l = 1$ features and Frobenius norms of the $l = 2$ features,

\begin{equation*}
\hypertarget{d0p118}{}e_{i}^{(t)} = \begin{cases}
{\mathrm{MLP}}^{(t)}\left( \mathbf{x}_{i}^{(t,0)} \right), & 1 \leq t < T, \\
{\mathrm{MLP}}^{(t)}\left( \mathbf{x}_{i}^{(T,0)},\left\| \mathbf{x}_{i}^{(T,1)} \right\|_{2},\left\| \mathbf{x}_{i}^{(T,2)} \right\|_{F} \right), & t = T.
\end{cases}\tag{18}
\end{equation*}

\begin{equation*}
\hypertarget{d0p119}{}E_{i} = \sum_{t = 1}^{T}e_{i}^{(t)}.\tag{19}
\end{equation*}

\Needspace{6\baselineskip}
\begin{equation*}
\hypertarget{d0p120}{}E = \sum_{i}\left\lbrack E_{Z_{i}}^{\mathrm{ref}} + \mu_{E} + \sigma_{F}\left( E_{i} \right) \right\rbrack.\tag{20}
\end{equation*}

The invariant readouts are two-layer MLPs with SiLU activations, and their layer contributions sum to $E_{i}$. In the total energy expression, the fixed scale $\sigma_{F}$ is the root mean square of the training force components, and $E_{Z_{i}}^{\mathrm{ref}}$ and $\mu_{E}$ are the atomic reference energy and per-atom energy shift, respectively. For the universal model, we also include the Ziegler-Biersack-Littmark (ZBL) potential\citegroup{\cnum{d0p230}{75},\cnum{d0p238}{83},\cnum{d0p239}{84}}. The retained contraction paths, output normalization and further architectural details are provided in \textcolor{preprintaccent}{\textbf{Supplementary Note 1}}.

\Needspace{6\baselineskip}\subsection{Model training}

We trained the interatomic potentials by minimizing a weighted loss on reference energies and atomic forces, with an additional stress term for the universal model. Energy errors were normalized by the number of atoms, and force and stress errors were averaged over their components, giving the following loss for a structure containing $n$ atoms:

\begin{equation*}
\hypertarget{d0p124}{}\mathcal{L}_{q} = \lambda_{E}\left| \frac{E - E^{\mathrm{ref}}}{n} \right|^{q} + \frac{\lambda_{F}}{3n}\left\| \mathbf{F} - \mathbf{F}^{\mathrm{ref}} \right\|_{q}^{q} + \frac{\lambda_{S}}{6}\left\| \mathbf{S} - \mathbf{S}^{\mathrm{ref}} \right\|_{q}^{q}.\tag{21}
\end{equation*}

Here, $\mathbf{F}$ refers to atomic forces, $\mathbf{S}$ contains the six stress components in Voigt notation, and the superscript ref denotes reference values. The norm is the entrywise $\ell_{1}$ norm for $q = 1$ and the entrywise $\ell_{2}$ norm for $q = 2$, with $q = 1$ used for LiPS and the universal model and $q = 2$ for 3BPA and Ac-Ala\textsubscript{3}-NHMe. The weights $\lambda_{E}$, $\lambda_{F}$ and $\lambda_{S}$ control the energy, force and stress contributions, respectively, with $\lambda_{S} = 0$ for models trained without stresses.

All EMBRACE models were trained using AdamW\citegroup{\cnum{d0p240}{85}} with 2 interaction layers, 8 radial basis functions and symmetric contractions up to correlation order three. The 3BPA models used 32 channels and a cutoff radius of 5~Å. The LiPS, Ac-Ala\textsubscript{3}-NHMe and universal models used 64 channels and a cutoff radius of 6~Å, with $l_{\mathrm{cut}} = 2\ $and $l_{\max} = 4$. Further training details for EMBRACE are provided in \textcolor{preprintaccent}{\textbf{Supplementary Note 5}}.

\Needspace{6\baselineskip}\subsection{Kernel benchmarks}

Following a kernel microbenchmark approach similar to FlashTP\citegroup{\cnum{d0p226}{71}}, we measured forward tensor coupling and scatter aggregation on synthetic graphs with 2,000 nodes, 64,000 directed edges and 32 feature channels. Node features, edge directions and coupling weights were prepared before timing, together with angular basis values required by each implementation. Each timed evaluation gathered neighboring node features, computed weighted tensor products and invariant projections along the edges, and scatter-summed their contributions at the receiving nodes to obtain

\begin{equation*}
\hypertarget{d0p129}{}{\widetilde{A}}_{i,c}^{(l)} = \sum_{j \in N(i)}\left\lbrack \sum_{\left( l_{1},l_{2} \right) \in \mathcal{P}_{l}}w_{ij,c}^{\left( l_{1},l_{2},l \right)}\left\lbrack H_{j,c}^{\left( l_{1} \right)} \otimes_{\mathrm{Cart}}T_{ij}^{\left( l_{2} \right)} \right\rbrack^{(l)}+ \delta_{l0}\sum_{l' = l_{\mathrm{cut}} + 1}^{l_{\max}}w_{ij,c}^{\left( l' \right)}p_{ij,c}^{\left( l' \right)} \right\rbrack.\tag{22}
\end{equation*}

Tensor product-only benchmarks omitted the invariant-projection term and all implementations used the same natural-parity coupling paths with a separate weight for each channel and path. Peak allocated GPU memory was recorded while latency (ms/eval) was averaged over 30 forward evaluations after 10 warmup iterations, excluding compilation and the initial execution for compiled runs. The timing boundaries, memory accounting and implementation details are given in \textcolor{preprintaccent}{\textbf{Supplementary Note 2}}.

\Needspace{10\baselineskip}\subsection{MD stability criteria}

To evaluate LiPS MD stability, five independent trajectories of the 83-atom periodic system were propagated for 50~ps at 520~K with a 0.25~fs timestep and a Nosé-Hoover thermostat. A trajectory was considered unstable when the integrated absolute deviation between the reference RDF and the simulated RDF averaged over a 1~ps window exceeded 1.0\,\citegroup{\cnum{d0p193}{38}}.

EMBRACE peptide stability was assessed using 12 independent 1~ns Langevin simulations for each training set at each of 300 and 500~K, with a 1~fs timestep. Covalent bond lengths were monitored every 100 steps, and a trajectory was classified as unstable if any monitored bond exceeded 2~Å\citegroup{\cnum{d0p241}{86}}.

\Needspace{6\baselineskip}\subsection{Transport analysis}

The Li diffusion coefficient was estimated from the mean squared displacement using the Einstein relation

\begin{equation*}
\hypertarget{d0p136}{}D_{\mathrm{Li}} = \lim_{t \rightarrow \infty}\frac{\left\langle \frac{1}{N_{\mathrm{Li}}}\sum_{i = 1}^{N_{\mathrm{Li}}}\left| r_{i}(t) - r_{i}(0) \right|^{2} \right\rangle}{6t},\tag{23}
\end{equation*}

where $N_{\mathrm{Li}}$ is the number of Li atoms, $\mathbf{r}_{i}(t)$ denotes the drift-corrected position of atom $i$ at time $t$, and the brackets indicate averaging over time origins. We evaluated the finite-lag estimate after excluding the initial 5~ps\citegroup{\cnum{d0p193}{38}} and calculated the single-origin MSD in \hyperlink{d0p52}{\textbf{Fig. 4c}} separately over 0-50~ps.

For the composition-dependent transport calculations, three distinct starting structures per composition were taken from a published glass-ceramic LiPS database\citegroup{\cnum{d0p242}{87}} and prepared at a density of 1.75 g~cm\textsuperscript{\ensuremath{-}3}. Each structure was propagated for 50~ps in the NVT ensemble using the Nosé-Hoover chain thermostat\citegroup{\cnum{d0p243}{88}} in ASE\citegroup{\cnum{d0p244}{89}} with a 0.5~fs timestep. For the composition and density tests, Nernst-Einstein conductivities at 500, 600 and 700~K were used to fit $\ln(\sigma T)$ as a linear function of inverse temperature, yielding activation energies and extrapolated conductivities at 298~K. Initial-structure preparation is described in \textcolor{preprintaccent}{\textbf{Supplementary Note 6}}.

\Needspace{6\baselineskip}\subsection{Conformation analysis}

Conformational sampling at 500~K was assessed by comparing distributions of two backbone dihedral pairs with those of the MD22 AIMD reference\citegroup{\cnum{d0p199}{44}}. Configurations from the first 85~ps of 12 MD runs per model were sampled at 0.1~ps intervals and pooled, yielding 10,212~frames per model. The reference trajectory was subsampled to 851 evenly spaced frames over its approximately 85~ps duration. For each dihedral pair, we constructed two-dimensional histograms using 5\textdegree{} bins and applied Gaussian smoothing with a standard deviation of 1.3 bins and periodic boundary conditions. The resulting distributions were normalized to unit probability and compared with the AIMD reference using the Jensen-Shannon divergence (JSD), calculated with natural logarithms.

\Needspace{6\baselineskip}\subsection{Scaling analysis}

The scaling comparison included EMBRACE, MACE and SevenNet-l3i5-r6\,\citegroup{\cnum{d0p204}{49}} models trained on the combined MatPES and MP-ALOE dataset\citegroup{\cnum{d0p203}{48}}, together with MPtrj-trained EquiformerV3\,\citegroup{\cnum{d0p205}{50}} and Allegro-MP-L-0.1\,\citegroup{\cnum{d0p201}{46}} checkpoints. Cartesian universal models consisted of CarNet-MatPES-3layers, trained on MatPES, and TACE-v1-OAM-M, pretrained on OMat24 and fine-tuned on sAlex and MPtrj.

Computational scaling was evaluated for silicon supercells using ASE VelocityVerlet MD with a 1~fs timestep and energy, force and stress evaluations at every timed step. Timings were reported as medians over three trials of 200 steps following 10 warmup steps, with model-specific acceleration settings detailed in \textcolor{preprintaccent}{\textbf{Supplementary Fig. 3}}.

\Needspace{6\baselineskip}\subsection{Zirconia heating simulations}

We constructed a 1,500-atom supercell by replicating the r\textsuperscript{2}SCAN-relaxed monoclinic ZrO\textsubscript{2} cell from the Materials Project\citegroup{\cnum{d0p245}{90}} (mp-2858) 5 \ensuremath{\times} 5 \ensuremath{\times} 5 times. Trajectories started from identical atomic positions and momenta and were propagated using fully flexible-cell Martyna-Tobias-Klein NPT dynamics\citegroup{\cnum{d0p246}{91}} at 0~GPa with a 1~fs time step. We increased the target temperature from 10 to 3,000~K in 10~K increments, holding each temperature for 5~ps, for a total of 1.5~ns. For comparison with experimental powder X-ray diffraction, we averaged calculated intensities over ten configurations sampled at 0.5~ps intervals at each of 300, 1,710 and 2,780~K. Further simulation details are provided in \textcolor{preprintaccent}{\textbf{Supplementary Note 7}}.

\Needspace{6\baselineskip}\subsection{Application simulations}

For tensile deformation of amorphous silica, we simulated a 2,304-atom cell at 300~K using a Nosé-Hoover thermostat and a 0.5~fs timestep. We built a 2 \ensuremath{\times} 2 \ensuremath{\times} 3 supercell from a 192-atom amorphous silica structure\citegroup{\cnum{d0p211}{56}}, minimized its energy at fixed cell dimensions and equilibrated it for 50~ps at 300~K in the NPT ensemble. A constant true strain rate was imposed along the loading direction to reach an engineering strain of 35\% over 100~ps, followed by a 20~ps hold.

For ethylene combustion, we performed three NVT simulations of 100 C\textsubscript{2}H\textsubscript{4} and 300 O\textsubscript{2} molecules at a density of 0.25~g~cm\textsuperscript{\ensuremath{-}3} using a Nosé-Hoover thermostat and a 0.5~fs timestep. The 1~ns temperature schedule consisted of three equal intervals for heating from 300 to 3,000~K, holding at 3,000~K and cooling to 300~K.

Graphene rippling was simulated using an initially flat sheet of 8,640 atoms with periodic boundaries in the two in-plane directions. We propagated the system for 500~ps at 300~K using a Nosé-Hoover chain thermostat\citegroup{\cnum{d0p243}{88}} and a 1~fs timestep.

For sputtering, we simulated ten independent Ar-ion impacts on each of Cu(001), Cu(110) and Cu(111) at each incident energy of 200, 300 and 400~eV. The pristine slabs contained 2,704, 2,574 and 2,912 Cu atoms, respectively, and were equilibrated at 300 K with the bottom two atomic planes fixed. Collision trajectories were propagated for 2~ps using velocity Verlet integration without a thermostat and with an adaptive timestep. Additional simulation parameters and property definitions are provided in \textcolor{preprintaccent}{\textbf{Supplementary Note 7}}.

\ppheading{Code Availability}

The EMBRACE code, pretrained models and example notebooks will be made publicly available at \mbox{\url{https://github.com/snu-micc/EMBRACE}}.

\ppheading{Funding}

This work was supported by the National Research Foundation of Korea (NRF) funded by the Korean government (MSIT) (RS-2026-25497625 and RS-2026-25608294).

\ppheading{Author Contributions}

M. Kim conceptualized the problem, designed the methods, performed the computational experiments and analyses, and wrote the initial draft of the manuscript. Y. Jung conceptualized the problem, discussed the results, edited the manuscript, and supervised the project.

\ppheading{Competing Interests}

The authors declare no competing interests.

\ppheading{AI Use Declaration}

ChatGPT and Codex (OpenAI) were used to assist with model implementation, simulations and data analysis. These tools, together with Claude (Anthropic), also supported manuscript preparation. The authors critically reviewed and verified all AI-assisted work and take full responsibility for the scientific content and conclusions.

\Needspace{9\baselineskip}\phantomsection\section*{References}\addcontentsline{toc}{section}{References}

\begingroup\small\setlength{\parskip}{2.6pt}\sloppy\hyphenpenalty=500

\refentry{d0p156}{1}Wang, T. et al. Ab initio characterization of protein molecular dynamics with AI2BMD. \textit{Nature} \textbf{635,} 1019-1027 (2024). \url{https://doi.org/10.1038/s41586-024-08127-z}

\refentry{d0p157}{2}Stevenson, J. M. et al. Evidence for multi-Li\textsuperscript{+} clustering in lithium-ion battery electrolytes. \textit{Nature} \textbf{658,} 636-642 (2026). \url{https://doi.org/10.1038/s41586-026-11138-7}

\refentry{d0p158}{3}Li, X.-Y. et al. Probing far-from-equilibrium dynamics of electrical double layers. \textit{Nature} \textbf{657,} 661-667 (2026). \url{https://doi.org/10.1038/s41586-026-10986-7}

\refentry{d0p159}{4}Kashefolgheta, S. et al. Evaluating Classical Force Fields against Experimental Cross-Solvation Free Energies. \textit{J. Chem. Theory} \textit{Comput}\textit{.} \textbf{16,} 7556-7580 (2020). \url{https://doi.org/10.1021/acs.jctc.0c00688}

\refentry{d0p160}{5}Bartók, A. P., Payne, M. C., Kondor, R. \& Csányi, G. Gaussian Approximation Potentials: The Accuracy of Quantum Mechanics, without the Electrons. \textit{Phys. Rev. Lett.} \textbf{104,} 136403 (2010). \url{https://doi.org/10.1103/PhysRevLett.104.136403}

\refentry{d0p161}{6}Mouvet, F., Villard, J., Bolnykh, V. \& Rothlisberger, U. Recent Advances in First-Principles Based Molecular Dynamics. \textit{Acc. Chem. Res.} \textbf{55,} 221-230 (2022). \url{https://doi.org/10.1021/acs.accounts.1c00503}

\refentry{d0p162}{7}Behler, J. \& Parrinello, M. Generalized Neural-Network Representation of High-Dimensional Potential-Energy Surfaces. \textit{Phys. Rev. Lett.} \textbf{98,} 146401 (2007). \url{https://doi.org/10.1103/PhysRevLett.98.146401}

\refentry{d0p163}{8}Choi, J. et al. AI for Accelerated Materials Discovery: From Generative Design to Autonomous Realization. \textit{Chem. Rev.} \textbf{126,} 8644-8693 (2026). \url{https://doi.org/10.1021/acs.chemrev.6c00154}

\refentry{d0p164}{9}Lim, H., Choung, S., Moon, J. \& Han, J. W. Angular relational knowledge distillation of machine learning interatomic potentials for scalable catalyst exploration. \textit{npj} \textit{Comput}\textit{. Mater.} \textbf{12,} 193 (2026). \url{https://doi.org/10.1038/s41524-026-02062-5}

\refentry{d0p165}{10}Choi, J. \& Jung, Y. Large-scale screening of high-entropy materials for superionic solid electrolytes. \textit{npj} \textit{Comput}\textit{. Mater.} \textbf{12,} 187 (2026). \url{https://doi.org/10.1038/s41524-026-02116-8}

\refentry{d0p166}{11}Liang, T. et al. NEP89: universal neuroevolution potential for inorganic and organic materials across 89 elements. \textit{Nat.} \textit{Comput}\textit{. Sci.} \textbf{6,} 789-801 (2026). \url{https://doi.org/10.1038/s43588-026-01009-6}

\refentry{d0p167}{12}Mazitov, A. et al. PET-MAD as a lightweight universal interatomic potential for advanced materials modeling. \textit{Nat. Commun.} \textbf{16,} 10653 (2025). \url{https://doi.org/10.1038/s41467-025-65662-7}

\refentry{d0p168}{13}Cheng, B. Cartesian atomic cluster expansion for machine learning interatomic potentials. \textit{npj} \textit{Comput}\textit{. Mater.} \textbf{10,} 157 (2024). \url{https://doi.org/10.1038/s41524-024-01332-4}

\refentry{d0p169}{14}Zhang, L., Han, J., Wang, H., Car, R. \& E, W. Deep Potential Molecular Dynamics: A Scalable Model with the Accuracy of Quantum Mechanics. \textit{Phys. Rev. Lett.} \textbf{120,} 143001 (2018). \url{https://doi.org/10.1103/PhysRevLett.120.143001}

\refentry{d0p170}{15}Bartók, A. P., Kondor, R. \& Csányi, G. On representing chemical environments. \textit{Phys. Rev. B} \textbf{87,} 184115 (2013). \url{https://doi.org/10.1103/PhysRevB.87.184115}

\refentry{d0p171}{16}Drautz, R. Atomic cluster expansion for accurate and transferable interatomic potentials. \textit{Phys. Rev. B} \textbf{99,} 014104 (2019). \url{https://doi.org/10.1103/PhysRevB.99.014104}

\refentry{d0p172}{17}Bochkarev, A., Lysogorskiy, Y. \& Drautz, R. Graph Atomic Cluster Expansion for Semilocal Interactions beyond Equivariant Message Passing. \textit{Phys. Rev. X} \textbf{14,} 021036 (2024). \url{https://doi.org/10.1103/PhysRevX.14.021036}

\refentry{d0p173}{18}Gilmer, J., Schoenholz, S. S., Riley, P. F., Vinyals, O. \& Dahl, G. E. Neural Message Passing for Quantum Chemistry. \textit{Proc. Mach. Learn. Res.} \textbf{70,} 1263-1272 (2017). \url{https://proceedings.mlr.press/v70/gilmer17a.html}

\refentry{d0p174}{19}Schütt, K. T. et al. SchNet: A continuous-filter convolutional neural network for modeling quantum interactions. \textit{Adv. Neural Inf. Process. Syst.} \textbf{30} (2017). \url{https://papers.nips.cc/paper_files/paper/2017/hash/303ed4c69846ab36c2904d3ba8573050-Abstract.html}

\refentry{d0p175}{20}Schütt, K. T., Unke, O. T. \& Gastegger, M. Equivariant message passing for the prediction of tensorial properties and molecular spectra. \textit{Proc. Mach. Learn. Res.} \textbf{139,} 9377-9388 (2021). \url{https://proceedings.mlr.press/v139/schutt21a.html}

\refentry{d0p176}{21}Batzner, S. et al. E(3)-equivariant graph neural networks for data-efficient and accurate interatomic potentials. \textit{Nat. Commun.} \textbf{13,} 2453 (2022). \url{https://doi.org/10.1038/s41467-022-29939-5}

\refentry{d0p177}{22}Batatia, I., Kovács, D. P., Simm, G. N. C., Ortner, C. \& Csányi, G. MACE: Higher Order Equivariant Message Passing Neural Networks for Fast and Accurate Force Fields. \textit{Adv. Neural Inf. Process. Syst.} \textbf{35,} 11423-11436 (2022). \url{https://arxiv.org/abs/2206.07697}

\refentry{d0p178}{23}Passaro, S. \& Zitnick, C. L. Reducing SO(3) Convolutions to SO(2) for Efficient Equivariant GNNs. \textit{Proc. Mach. Learn. Res.} \textbf{202,} 27420-27438 (2023). \url{https://proceedings.mlr.press/v202/passaro23a.html}

\refentry{d0p179}{24}Luo, S., Chen, T. \& Krishnapriyan, A. S. Enabling Efficient Equivariant Operations in the Fourier Basis via Gaunt Tensor Products. International Conference on Learning Representations (2024). \url{https://openreview.net/forum?id=mhyQXJ6JsK}

\refentry{d0p180}{25}Zaverkin, V. et al. Higher-Rank Irreducible Cartesian Tensors for Equivariant Message Passing. \textit{Adv. Neural Inf. Process. Syst.} \textbf{37,} 124025-124068 (2024). \url{https://proceedings.neurips.cc/paper_files/paper/2024/hash/e00573ccc366b57d0d66497c2e21919f-Abstract-Conference.html}

\refentry{d0p181}{26}Chen, Q., Pattamatta, A. S. L. S., Wang, B., Srolovitz, D. J. \& Wen, M. Atomistic machine learning with irreducible Cartesian natural tensors. \textit{Nat. Commun.} \textbf{17,} 10282 (2026). \url{https://doi.org/10.1038/s41467-026-77263-z}

\refentry{d0p182}{27}Shapeev, A. V. Moment Tensor Potentials: A Class of Systematically Improvable Interatomic Potentials. \textit{Multiscale Model. Simul.} \textbf{14,} 1153-1173 (2016). \url{https://doi.org/10.1137/15M1054183}

\refentry{d0p183}{28}Wen, M., Huang, W.-F., Dai, J. \& Adhikari, S. Cartesian atomic moment machine learning interatomic potentials. \textit{npj} \textit{Comput}\textit{. Mater.} \textbf{11,} 128 (2025). \url{https://doi.org/10.1038/s41524-025-01623-4}

\refentry{d0p184}{29}Simeon, G. \& De Fabritiis, G. TensorNet: Cartesian Tensor Representations for Efficient Learning of Molecular Potentials. \textit{Adv. Neural Inf. Process. Syst.} \textbf{36,} 37334-37353 (2023). \url{https://proceedings.neurips.cc/paper_files/paper/2023/hash/75c2ec5f98d7b2f50ad68033d2c07086-Abstract-Conference.html}

\refentry{d0p185}{30}Xu, Z., Xie, W., Xie, D. \& Hu, P. TACE: A unified Irreducible Cartesian Tensor Framework for Atomistic Machine Learning. Preprint at \url{https://arxiv.org/abs/2509.14961v2} (2025).

\refentry{d0p186}{31}Frank, J. T., Unke, O. T., Müller, K.-R. \& Chmiela, S. A Euclidean transformer for fast and stable machine learned force fields. \textit{Nat. Commun.} \textbf{15,} 6539 (2024). \url{https://doi.org/10.1038/s41467-024-50620-6}

\refentry{d0p187}{32}Aykent, S. \& Xia, T. GotenNet: Rethinking Efficient 3D Equivariant Graph Neural Networks. International Conference on Learning Representations (2025). \url{https://openreview.net/forum?id=5wxCQDtbMo}

\refentry{d0p188}{33}Cen, J. et al. Are High-Degree Representations Really Unnecessary in Equivariant Graph Neural Networks? \textit{Adv. Neural Inf. Process. Syst.} \textbf{37} (2024). \url{https://doi.org/10.52202/079017-0826}

\refentry{d0p189}{34}Geiger, M. \& Smidt, T. e3nn: Euclidean Neural Networks. Preprint at \url{https://doi.org/10.48550/arXiv.2207.09453} (2022).

\refentry{d0p190}{35}NVIDIA. cuEquivariance. Software (2026). \url{https://github.com/NVIDIA/cuEquivariance}

\refentry{d0p191}{36}Kovács, D. P. et al. Linear Atomic Cluster Expansion Force Fields for Organic Molecules: Beyond RMSE. \textit{J. Chem. Theory} \textit{Comput}\textit{.} \textbf{17,} 7696-7711 (2021). \url{https://doi.org/10.1021/acs.jctc.1c00647}

\refentry{d0p192}{37}Grisafi, A., Wilkins, D. M., Csányi, G. \& Ceriotti, M. Symmetry-Adapted Machine Learning for Tensorial Properties of Atomistic Systems. \textit{Phys. Rev. Lett.} \textbf{120,} 036002 (2018). \url{https://doi.org/10.1103/PhysRevLett.120.036002}

\refentry{d0p193}{38}Fu, X. et al. Forces are not Enough: Benchmark and Critical Evaluation for Machine Learning Force Fields with Molecular Simulations. \textit{Trans. Mach. Learn. Res.} (2023). \url{https://openreview.net/forum?id=A8pqQipwkt}

\refentry{d0p194}{39}Guo, H., Wang, Q., Urban, A. \& Artrith, N. Artificial Intelligence-Aided Mapping of the Structure-Composition-Conductivity Relationships of Glass-Ceramic Lithium Thiophosphate Electrolytes. \textit{Chem. Mater.} \textbf{34,} 6702-6712 (2022). \url{https://doi.org/10.1021/acs.chemmater.2c00267}

\refentry{d0p195}{40}Fragapane, N. L. \& Deringer, V. L. Amorphous materials as a frontier challenge for universal interatomic potentials. Preprint at \url{https://arxiv.org/abs/2607.11384} (2026).

\refentry{d0p196}{41}Chu, I.-H. et al. Insights into the Performance Limits of the Li\textsubscript{7}P\textsubscript{3}S\textsubscript{11} Superionic Conductor: A Combined First-Principles and Experimental Study. \textit{ACS Appl. Mater. Interfaces} \textbf{8,} 7843-7853 (2016). \url{https://doi.org/10.1021/acsami.6b00833}

\refentry{d0p197}{42}Tao, Y., Chen, S., Liu, D., Peng, G., Yao, X. \& Xu, X. Lithium Superionic Conducting Oxysulfide Solid Electrolyte with Excellent Stability against Lithium Metal for All-Solid-State Cells. \textit{J.} \textit{Electrochem}\textit{. Soc.} \textbf{163,} A96-A101 (2016). \url{https://doi.org/10.1149/2.0311602jes}

\refentry{d0p198}{43}Garcia-Mendez, R., Smith, J. G., Neuefeind, J. C., Siegel, D. J. \& Sakamoto, J. Correlating Macro and Atomic Structure with Elastic Properties and Ionic Transport of Glassy Li\textsubscript{2}S-P\textsubscript{2}S\textsubscript{5} (LPS) Solid Electrolyte for Solid-State Li Metal Batteries. \textit{Adv. Energy Mater.} \textbf{10,} 2000335 (2020). \url{https://doi.org/10.1002/aenm.202000335}

\refentry{d0p199}{44}Chmiela, S. et al. Accurate global machine learning force fields for molecules with hundreds of atoms. \textit{Sci. Adv.} \textbf{9,} eadf0873 (2023). \url{https://doi.org/10.1126/sciadv.adf0873}

\refentry{d0p200}{45}Poltavsky, I. et al. Crash testing machine learning force fields for molecules, materials, and interfaces: model analysis in the TEA Challenge 2023. \textit{Chem. Sci.} \textbf{16,} 3720-3737 (2025). \url{https://doi.org/10.1039/D4SC06529H}

\refentry{d0p201}{46}Musaelian, A. et al. Learning local equivariant representations for large-scale atomistic dynamics. \textit{Nat. Commun.} \textbf{14,} 579 (2023). \url{https://doi.org/10.1038/s41467-023-36329-y}

\refentry{d0p202}{47}Kaplan, A. D. et al. A Foundational Potential Energy Surface Dataset for Materials. Preprint at \url{https://arxiv.org/abs/2503.04070} (2025).

\refentry{d0p203}{48}Kuner, M. C., Kaplan, A. D., Persson, K. A., Asta, M. \& Chrzan, D. C. MP-ALOE: an r\textsuperscript{2}SCAN dataset for universal machine learning interatomic potentials. \textit{npj} \textit{Comput}\textit{. Mater.} \textbf{11,} 352 (2025). \url{https://doi.org/10.1038/s41524-025-01834-9}

\refentry{d0p204}{49}Park, Y., Kim, J., Hwang, S. \& Han, S. Scalable Parallel Algorithm for Graph Neural Network Interatomic Potentials in Molecular Dynamics Simulations. \textit{J. Chem. Theory} \textit{Comput}\textit{.} \textbf{20,} 4857-4868 (2024). \url{https://doi.org/10.1021/acs.jctc.4c00190}

\refentry{d0p205}{50}Liao, Y.-L. et al. EquiformerV3: Scaling Efficient, Expressive, and General SE(3)-Equivariant Graph Attention Transformers. Preprint at \url{https://doi.org/10.48550/arXiv.2604.09130} (2026).

\refentry{d0p206}{51}Deng, B. et al. CHGNet as a pretrained universal neural network potential for charge-informed atomistic modelling. \textit{Nat. Mach. Intell.} \textbf{5,} 1031-1041 (2023). \url{https://doi.org/10.1038/s42256-023-00716-3}

\refentry{d0p207}{52}Schmidt, J., Wang, H.-C., Cerqueira, T. F. T., Botti, S. \& Marques, M. A. L. A dataset of 175k stable and metastable materials calculated with the PBEsol and SCAN functionals. \textit{Sci. Data} \textbf{9,} 64 (2022). \url{https://doi.org/10.1038/s41597-022-01177-w}

\refentry{d0p208}{53}Sharada, S. M., Karlsson, R. K. B., Maimaiti, Y., Voss, J. \& Bligaard, T. Adsorption on transition metal surfaces: Transferability and accuracy of DFT using the ADS41 dataset. \textit{Phys. Rev. B} \textbf{100,} 035439 (2019). \url{https://doi.org/10.1103/PhysRevB.100.035439}

\refentry{d0p209}{54}Trepte, K. \& Voss, J. Data-driven and constrained optimization of semi-local exchange and nonlocal correlation functionals for materials and surface chemistry. \textit{J.} \textit{Comput}\textit{. Chem.} \textbf{43,} 1104-1112 (2022). \url{https://doi.org/10.1002/jcc.26872}

\refentry{d0p210}{55}Guren, M. G., Bore, S. L., Renard, F. \& Sveinsson, H. A. Energy dissipation at the atomic scale explains how fracture energy depends on crack velocity in silica glass. Preprint at \url{https://arxiv.org/abs/2605.03457} (2026).

\refentry{d0p211}{56}Sveinsson, H. A. Allegro machine learned interatomic potential for silica up to 15000 K (version v2). Zenodo (2026). \url{https://doi.org/10.5281/zenodo.20053085}

\refentry{d0p212}{57}Oerder, R., Schmieden, G. \& Hamaekers, J. Multi-fidelity learning for atomistic models via trainable data embeddings. \textit{Mach. Learn. Sci. Technol.} \textbf{6,} 045004 (2025). \url{https://doi.org/10.1088/2632-2153/ae0d41}

\refentry{d0p213}{58}Khadka, R., van de Walle, A. \& Tepesch, P. Application of pretrained universal machine learning force-fields for phase transitions prediction in ZrO\textsubscript{2}. Preprint at \url{https://arxiv.org/abs/2611.23535} (2026).

\refentry{d0p214}{59}McMurdie, H. F. et al. Standard X-ray diffraction powder patterns from the JCPDS Research Associateship. \textit{Powder} \textit{Diffr}\textit{.} \textbf{1,} 265-275 (1986). \url{https://doi.org/10.1017/S0885715600011829}

\refentry{d0p215}{60}Guinebretière, R. et al. Coupling between elastic strains and phase transition in dense pure zirconia polycrystals. \textit{Phys. Rev. Mater.} \textbf{6,} 013602 (2022). \url{https://doi.org/10.1103/PhysRevMaterials.6.013602}

\refentry{d0p216}{61}Hong, Q.-J. et al. Combined computational and experimental investigation of high temperature thermodynamics and structure of cubic ZrO\textsubscript{2} and HfO\textsubscript{2}. \textit{Sci. Rep.} \textbf{8,} 14962 (2018). \url{https://doi.org/10.1038/s41598-018-32848-7}

\refentry{d0p217}{62}Pabst, W. \& Gregorová, E. Elastic properties of silica polymorphs - a review. \textit{Ceram.} \textit{Silik}\textit{.} \textbf{57,} 167-184 (2013). \url{https://www.ceramics-silikaty.cz/2013/pdf/2013_03_167.pdf}

\refentry{d0p218}{63}Smith, W. L. \& Michalske, T. A. Inert strength of pristine silica glass fibers. Sandia National Laboratories, Report SAND92-1107 (1993). \url{https://doi.org/10.2172/10110576}

\refentry{d0p219}{64}Griffioen, W. Optical fiber mechanical reliability. PhD thesis, Eindhoven University of Technology (1995). \url{https://doi.org/10.6100/IR435417}

\refentry{d0p220}{65}Fasolino, A., Los, J. H. \& Katsnelson, M. I. Intrinsic ripples in graphene. \textit{Nat. Mater.} \textbf{6,} 858-861 (2007). \url{https://doi.org/10.1038/nmat2011}

\refentry{d0p221}{66}Lee, S. Effect of Intrinsic Ripples on Elasticity of the Graphene Monolayer. \textit{Nanoscale Res. Lett.} \textbf{10,} 422 (2015). \url{https://doi.org/10.1186/s11671-015-1135-5}

\refentry{d0p222}{67}Meyer, J. C. et al. The structure of suspended graphene sheets. \textit{Nature} \textbf{446,} 60-63 (2007). \url{https://doi.org/10.1038/nature05545}

\refentry{d0p223}{68}Thiemann, F. L., Scalliet, C., Müller, E. A. \& Michaelides, A. Defects induce phase transition from dynamic to static rippling in graphene. \textit{Proc. Natl Acad. Sci. USA} \textbf{122,} e2416932122 (2025). \url{https://doi.org/10.1073/pnas.2416932122}

\refentry{d0p224}{69}Kress, J. D. et al. Molecular dynamics simulation of Cu and Ar ion sputtering of Cu (111) surfaces. \textit{J. Vac. Sci. Technol. A} \textbf{17,} 2819-2825 (1999). \url{https://doi.org/10.1116/1.581948}

\refentry{d0p225}{70}Kolasinski, R. D., Polk, J. E., Goebel, D. \& Johnson, L. K. Sputtering yield measurements at glancing incidence using a quartz crystal microbalance. \textit{J. Vac. Sci. Technol. A} \textbf{25,} 236-245 (2007). \url{https://doi.org/10.1116/1.2435375}

\refentry{d0p226}{71}Lee, S. Y. et al. FlashTP: Fused, Sparsity-Aware Tensor Product for Machine Learning Interatomic Potentials. \textit{Proc. Mach. Learn. Res.} \textbf{267,} 33143-33156 (2025). \url{https://proceedings.mlr.press/v267/lee25l.html}

\refentry{d0p227}{72}Bharadwaj, V., Glover, A., Buluç, A. \& Demmel, J. An Efficient Sparse Kernel Generator for O(3)-Equivariant Deep Networks. In 2025 Proceedings of the Conference on Applied and Computational Discrete Algorithms (ACDA), 32-46. \url{https://doi.org/10.1137/1.9781611979084.3}

\refentry{d0p228}{73}Zaverkin, V. et al. FlashCart: Fast Cartesian Tensor Products for Equivariant Interatomic Potentials. Preprint at \url{https://doi.org/10.48550/arXiv.2610.06409} (2026).

\refentry{d0p229}{74}Cheng, B. Latent Ewald summation for machine learning of long-range interactions. \textit{npj} \textit{Comput}\textit{. Mater.} \textbf{11,} 80 (2025). \url{https://doi.org/10.1038/s41524-025-01577-7}

\refentry{d0p230}{75}Kabylda, A. et al. Molecular Simulations with a Pretrained Neural Network and Universal Pairwise Force Fields. \textit{J. Am. Chem. Soc.} \textbf{147,} 33723-33734 (2025). \url{https://doi.org/10.1021/jacs.5c09558}

\refentry{d0p231}{76}Batatia, I. et al. MACE-POLAR-1: A Polarisable Electrostatic Foundation Model for Molecular Chemistry. Preprint at \url{https://doi.org/10.48550/arXiv.2602.19411} (2026).

\refentry{d0p232}{77}Chen, J.-L. et al. Grand-Canonical Equivariant Neural Potentials for Electrochemical Interfaces. \textit{J. Chem. Theory} \textit{Comput}\textit{.} \textbf{21,} 11039-11048 (2025). \url{https://doi.org/10.1021/acs.jctc.5c01381}

\refentry{d0p233}{78}Jang, K., Choi, J., Choi, J. W. \& Jung, Y. Pressure-regulated mechanochemistry at lithium metal-sulfide electrolyte interfaces. Preprint at \url{https://arxiv.org/abs/2609.01088} (2026).

\refentry{d0p234}{79}Smith, A. M., Lee, A. A. \& Perkin, S. The Electrostatic Screening Length in Concentrated Electrolytes Increases with Concentration. \textit{J. Phys. Chem. Lett.} \textbf{7,} 2157-2163 (2016). \url{https://doi.org/10.1021/acs.jpclett.6b00867}

\refentry{d0p235}{80}Schreiber, G. \& Fersht, A. R. Rapid, electrostatically assisted association of proteins. \textit{Nat. Struct. Biol.} \textbf{3,} 427-431 (1996). \url{https://doi.org/10.1038/nsb0596-427}

\refentry{d0p236}{81}Bhattacharyya, D. et al. Sub-Nanometer Mapping of the Interfacial Electric Field Profile Using a Vibrational Stark Shift Ruler. \textit{J. Am. Chem. Soc.} \textbf{144,} 14330-14338 (2022). \url{https://doi.org/10.1021/jacs.2c05563}

\refentry{d0p237}{82}Park, Y. et al. Polarizable atomic multipoles for learning long-range electrostatics. Preprint at \url{https://arxiv.org/abs/2605.05746} (2026).

\refentry{d0p238}{83}Batatia, I. et al. A foundation model for atomistic materials chemistry. \textit{J. Chem. Phys.} \textbf{163,} 184110 (2025). \url{https://doi.org/10.1063/5.0297006}

\refentry{d0p239}{84}Rhodes, B. et al. Orb-v3: atomistic simulation at scale. Preprint at \url{https://doi.org/10.48550/arXiv.2504.06231} (2025).

\refentry{d0p240}{85}Loshchilov, I. \& Hutter, F. Decoupled Weight Decay Regularization. In International Conference on Learning Representations (2019). \url{https://openreview.net/forum?id=Bkg6RiCqY7}

\refentry{d0p241}{86}Poltavsky, I. et al. Crash testing machine learning force fields for molecules, materials, and interfaces: molecular dynamics in the TEA challenge 2023. \textit{Chem. Sci.} \textbf{16,} 3738-3754 (2025). \url{https://doi.org/10.1039/D4SC06530A}

\refentry{d0p242}{87}Guo, H. \& Artrith, N. Structure database of glass-ceramic lithium thiophosphate electrolytes. Materials Cloud Archive 2022.17 (2022). \url{https://doi.org/10.24435/materialscloud:j5-tz}

\refentry{d0p243}{88}Martyna, G. J., Klein, M. L. \& Tuckerman, M. Nosé-Hoover chains: The canonical ensemble via continuous dynamics. \textit{J. Chem. Phys.} \textbf{97,} 2635-2643 (1992). \url{https://doi.org/10.1063/1.463940}

\refentry{d0p244}{89}Larsen, A. H. et al. The atomic simulation environment - a Python library for working with atoms. \textit{J. Phys.:} \textit{Condens}\textit{. Matter} \textbf{29,} 273002 (2017). \url{https://doi.org/10.1088/1361-648X/aa680e}

\refentry{d0p245}{90}Jain, A. et al. Commentary: The Materials Project: A materials genome approach to accelerating materials innovation. \textit{APL Mater.} \textbf{1,} 011002 (2013). \url{https://doi.org/10.1063/1.4812323}

\refentry{d0p246}{91}Martyna, G. J., Tobias, D. J. \& Klein, M. L. Constant pressure molecular dynamics algorithms. \textit{J. Chem. Phys.} \textbf{101,} 4177-4189 (1994). \url{https://doi.org/10.1063/1.467468}

\endgroup

\end{document}